\documentclass[a4paper,11pt]{article}

\usepackage[T1]{fontenc}
\usepackage{lmodern}
\usepackage[margin=29mm]{geometry}
\usepackage{amsmath,amssymb,amsthm,microtype}
\usepackage[hidelinks]{hyperref}
\usepackage{enumerate}
\usepackage[linesnumbered,vlined,nosemicolon]{algorithm2e}
\usepackage{tikz}
\usetikzlibrary{arrows.meta,decorations.pathreplacing}
\usepackage{authblk}

\newcommand{\N}{\mathbb N}
\newcommand{\Nz}{\mathbb N_0}
\newcommand{\Z}{\mathbb Z}
\newcommand{\NC}{\mathsf{NC}}
\newcommand{\FL}{\mathsf{FL}}
\newcommand{\NL}{\mathsf{NL}}
\newcommand{\sharpL}{\#\mathsf{L}}
\newcommand{\AC}{\mathsf{AC}}
\newcommand{\CeqL}{\mathsf{C}_{=}\mathsf{L}}
\newcommand{\TC}{\mathsf{TC}}
\newcommand{\val}{\operatorname{\mathsf{val}}}
\newcommand{\bigO}{\mathcal O}
\newcommand{\ep}{\varepsilon}
\newcommand{\CG}{\mathcal C}
\newcommand{\tests}{L}
\newcommand{\Al}{\Sigma_\#}
\newcommand{\Sc}{\mathsf{Sc}}
\newcommand{\front}{\operatorname{\mathsf{fr}}}
\newcommand{\Blocks}{\mathcal B}
\newcommand{\Rep}{\mathcal L}
\newcommand{\Et}{\mathcal T}
\newcommand{\pEt}{\widehat{\Et}}
\newcommand{\Tabs}{\mathsf{Tab}}
\newcommand{\lcp}{\operatorname{\mathsf{lcp}}}
\newcommand{\keep}{\operatorname{\mathsf{sel}}}
\newcommand{\rest}{\mathord\restriction}
\newcommand{\Int}[2]{[#1,#2)}
\numberwithin{equation}{section}
\newtheorem{theorem}{Theorem}[section]
\newtheorem{lemma}[theorem]{Lemma}

\title{String straight-line program equivalence in NC}
\author{Markus Lohrey and Silas Natterer}
\affil{University of Siegen, Germany}
\date{}

\begin{document}
\maketitle

\begin{abstract}
We show that the equivalence problem for straight-line programs
generating words belongs to $\TC^1\subseteq\NC^2$. Within the same bounds we compute the
length of the longest common prefix and, for unequal words, the
ordered pair of letters at the first mismatch. 
\end{abstract}

\section{Introduction}\label{sec-intro}

The idea of algorithms on compressed data is to solve a problem
directly on a compressed representation of the input. Suppose,
for instance, that we are given two compressed texts and want to
know whether they are identical. If they differ, we would also like
to find the first position where they differ. Comparing the two
compressed representations does not suffice, since a text may have
many different representations. Decompression alone may take
exponential time in the size of the compressed input. Can we solve
the problem in time polynomial in this size?

For words, straight-line programs are particularly well suited
for this purpose (see~\cite{Lohrey2012} for a survey).
A \emph{straight-line program}
(SLP) over a finite alphabet $\Sigma$ is a context-free grammar $G$ that produces
a single string, which we denote by $\val(G)\in\Sigma^*$.
In such a grammar, one can use variables for repeatedly appearing substrings.
Repeated doubling allows us to construct SLPs of size $n$ (a rough size measure
for an SLP is the total length of all right-hand sides in productions) that derive
a word of length $2^n$. Their clean mathematical formulation makes SLPs well suited
for studying algorithms on compressed strings. Moreover,
SLPs can also be applied to compression
formats that are used in practice. For instance, from the LZ77 factorization without
self-references of a word of length $N$ with $z$ LZ77-phrases
one can construct an SLP with $\bigO(z\log N)$
rules in polynomial time~\cite{CharikarEtAl2005,Rytter2003}.

\subsection{Algorithmic problems for SLPs}

Let us discuss some important algorithmic problems for SLPs.
Arguably the most fundamental problem in this context is
the \emph{random access problem}. We are given
an SLP $G$ and the binary representation of a position $i$ in $\val(G)$,
and the goal is to compute the symbol in $\val(G)$ at position $i$.
Once we know
the length of the word generated by each variable, we can follow
a single path in the derivation tree. At a concatenation $uv$
with $u,v\in\Sigma^*$ we continue with $u$ and $i$ if $i<|u|$
and with $v$ and $i-|u|$ otherwise.
Bille et al.~\cite{BilleEtAl2015} showed that on a word
RAM one can preprocess $G$ in linear time and space such that
each subsequent access takes time $\bigO(\log N)$, where
$N=|\val(G)|\ge2$. Another proof of this result that is based on a balancing procedure for SLPs
is presented in~\cite[Section~2.4]{GanardiJezLohrey2021}. Note that while $\log N$ is linearly bounded in the size of $G$, $N$
can be exponential in the SLP size.

A seemingly more difficult algorithmic problem for SLPs than random access is
the \emph{equivalence problem} for SLPs. It asks whether
$\val(G_1)=\val(G_2)$ for two given SLPs $G_1,G_2$ over $\Sigma$.
Polynomial time algorithms for this problem were obtained
independently by Hirshfeld, Jerrum and
Moller~\cite{HirshfeldJerrumMoller1996},
Mehlhorn, Sundar and Uhrig~\cite{MehlhornSundarUhrig1997}
and Plandowski~\cite{Plandowski1994}. Hirshfeld et al.\ used
the result to decide bisimilarity of normed context-free processes.
Plandowski used it to decide whether two morphisms agree on a
given context-free language. For Mehlhorn et al.\ the result
is implicit in their data structure for dynamic string.

A generalization of the equivalence problem is \emph{fully compressed pattern matching}.
Here one asks whether $\val(G_1)$ is a factor of $\val(G_2)$,
i.e., whether $\val(G_2)\in\Sigma^*\val(G_1)\Sigma^*$.
Karpinski, Rytter and Shinohara~\cite{KarpinskiRytterShinohara1995}
gave the first polynomial time algorithm for this problem.
Subsequent improvements are due to Miyazaki, Shinohara and
Takeda~\cite{MiyazakiShinoharaTakeda1997},
Lifshits~\cite{Lifshits2007} and Je\.z~\cite{Jez2015}.
Let $m\in\N$ be the total number of rules of $G_1$ and $G_2$ and
$M=|\val(G_1)|\ge2$ the length of the pattern. Je\.z's
recompression algorithm takes time $\bigO(m\log M)$ if arithmetic
on positions in the two words takes constant time. Recompression
also yields a simple algorithm for the equivalence problem
(see~\cite[Section~4.6.3]{BassinoEtAl2020}).

\subsection{Parallel algorithms for SLPs}

Let us now turn to parallel algorithms. We use the standard 
circuit complexity classes $\NC^i$, $\AC^i$ and $\TC^i$ and their union $\NC$, which, intuitively speaking, 
is the class of all problems that can be decided in polylogarithmic time using polynomially many processors;
see Section~\ref{sec-pct} for more details. Whether $\mathsf P = \NC$ is a major open problem in complexity theory.

Interesting algorithmic problems for SLPs that belong to $\NC$ are rare. 
In contrast, it is shown in \cite[Theorem~1]{LifshitsLohrey2006} that the random access problem for SLP-compressed strings
is $\mathsf P$-complete under $\NC$-reductions. Hence random access cannot be parallelized
efficiently unless $\mathsf P=\NC$. For a given SLP $G$ and a DFA $\mathcal{A}$, deciding whether $\mathcal{A}$ accepts $\val(G)$
is also $\mathsf P$-complete~\cite[Theorem~2]{MarkeySchnoebelen2004}. Here, one can even choose a fixed DFA. The problem enters
$\NC$ if one takes a fixed DFA with a solvable syntactic monoid~\cite{BeaudryEtAl1997}.

In~\cite[Section~16]{Lohrey2012} it is asked whether the
equivalence problem for SLPs is $\mathsf P$-complete or belongs
to $\NC$. The paper~\cite{KoenigLohrey2018}
proved that SLP inequivalence belongs to $\mathsf{RNC}^2$, i.e., the randomized version
of $\NC^2$ with no false positive answers.
The proof reduces SLP equivalence to a special case of polynomial identity testing (PIT), where
for every multiplication gate one of the two inputs is a monomial $a\cdot x^n$, where the exponent $n$ is given
in binary representation. It is then shown that this special case of PIT belongs to the complement of $\mathsf{RNC}^2$.
Later, Balaji, Perifel, Shirmohammadi and Worrell~\cite[Theorem~13]{BalajiEtAl2021} gave another proof
that SLP inequivalence belongs to randomized $\mathsf{NC}$ based on cyclotomic identity testing.

\subsection{The main result}

The question whether there is a deterministic $\NC$ algorithm
for SLP equivalence remained open
(see~\cite[Section~7]{KoenigLohrey2018}
and~\cite[Section~4.6.3]{BassinoEtAl2020}).
We answer this question affirmatively. In fact, we can also
compute the length of the longest common prefix and the two
letters at the first mismatch. For this we use the following definitions:
For words $u,v\in\Sigma^*$ let $\lcp(u,v)=
\max\{|w|:w\in\Sigma^*,\,u,v\in w\Sigma^*\}$ be the length
of their longest common prefix. Let $\#\notin\Sigma$ be a fresh symbol.

\begin{theorem}\label{thm-main}
Given SLPs $G_1$ and $G_2$ with
$w_i=\val(G_i)$ for $i\in\{1,2\}$, one can compute in $\TC^1$
\begin{itemize}
\item the binary representation of $k = \lcp(w_1,w_2)$ and
\item the pair $(a_1,a_2)$, where $a_i$ is the $(k+1)$-th symbol in $w_i\#$.
\end{itemize}
In particular, the equivalence problem for SLPs belongs to $\TC^1\subseteq\NC^2$.
\end{theorem}
Note that for $w_1=w_2$, the output is $|w_1|$ and $(\#,\#)$. If one word is a
proper prefix of the other, the end marker $\#$ occurs in exactly one
component. In particular, we can compare $w_1$ and $w_2$
lexicographically if $\Sigma$ is totally ordered. 

To prove Theorem~\ref{thm-main} we replace the comparison of
$w_1\#$ and $w_2\#$ by a list of comparisons of shorter factors,
called a \emph{test list}. These test lists satisfy two invariants
(see conditions~\eqref{point-A} and~\eqref{point-B} in Section~\ref{sec-reduce} for the formal definition).
\begin{itemize}
\item No comparison in the test list may report a mismatch
before the first mismatch of the two words. Every comparison
detecting this first mismatch must give the two letters in the
correct order (correctness).
\item If the first mismatch lies in a prescribed interval of the
original comparison, some comparison in the test list must detect
it sufficiently close to the centre of the two factors being
compared (completeness).
\end{itemize}
These requirements are preserved under composition, i.e., when we
replace each comparison in a test list by a list of comparisons
of shorter factors (Lemma~\ref{lem-product}).

Since the word lengths are at most exponential in the input length 
$n\in\N$, $\bigO(n)$ halvings suffice
to reach the smallest scale, at which we can compare individual
letters directly (see Lemma~\ref{lem-output}).
We compute test lists for different scales in parallel. Each scale
is a power of two and determines the maximal length of the factors compared
in the list. Suppose that for some $k\in\N$ we can already replace
a comparison by a list of comparisons at a scale smaller by a factor
of $2^k$. For each comparison in this list we have already computed
a test list that reduces the scale by another factor of $2^k$.
By composition we thus obtain a reduction by a factor of
$2^k\cdot 2^k=2^{2k}$ in a single round (see Lemma~\ref{lem-compose}
for the composition step). Hence we double the number of successive
halvings in each round and therefore need only $\bigO(\log n)$ rounds.

The first difficulty is to keep the test lists short.
Lemmas~\ref{lem-selection-size} and~\ref{lem-shorten} show that one can
select from a given test list a sublist consisting of $\mathsf{poly}(n)$
comparisons while preserving correctness and completeness.
A second difficulty is to keep the number of test lists
polynomial in $n$. We restrict ourselves to comparisons between
factors described by so-called contexts (Section~\ref{sec-front}).
Although there are only $\mathsf{poly}(n)$ contexts
(Lemma~\ref{lem-front}(b)), we may have
to compare the same two factors at exponentially many relative
shifts. To solve this problem, we introduce test lists that are
parameterized by the relative shift (Section~\ref{sec-param}).
Lemmas~\ref{lem-small} and~\ref{lem-large} show that it suffices
to store $\mathsf{poly}(n)$ parameterized test lists of length
$\mathsf{poly}(n)$ each.

\section{Preliminaries}\label{sec-prelim}

For integers $i,j\in\Z$ we write
$[i,j]=\{x\in\Z:i\le x\le j\}$ and
$\Int{i}{j}=\{x\in\Z:i\le x<j\}$. For $a\in\Z$ and
$I\subseteq\Z$ let $a+I=\{a+x:x\in I\}$.
For $A\subseteq\Z$ and $x\in\Z$ with $\{a\in A:a\le x\}\ne\emptyset$
define $\lfloor x\rfloor_A=\max\{a\in A:a\le x\}$.
All logarithms are to base two.

Consider a finite alphabet $\Gamma$. The empty word will be denoted by $\ep$. With $\Gamma^*$ we denote the set
of words over the alphabet $\Gamma$ and $\Gamma^+ = \Gamma^* \setminus \{\ep\}$.
The length of a word $w$ is denoted by $|w|$. For $k \in \N$ we write
$\Gamma^{\le k} = \{ w \in \Gamma^* : |w| \leq k \}$ and $\Gamma^{> k} = \{ w \in \Gamma^* : |w| > k \}$.
For a word $w \in \Gamma^+$ we number the positions in $w$ starting with $0$. If $w = a_0 a_1 \cdots a_{n-1}$
for $n \in \N$, then $w[i] = a_i$ for $i \in \Int{0}{n}$. Sometimes we also consider words whose positions range over
arbitrary integer intervals. For a word $w = a_k a_{k+1} \cdots a_\ell$ with positions from the integer interval $[k,\ell]$ and
$k \le i \leq j\leq \ell$ we write
$w[i,j] = a_i a_{i+1} \cdots a_j$.

Throughout this paper, $\Sigma$ will be a finite alphabet, $\# \notin \Sigma$ and $\Al = \Sigma \cup \{\#\}$.

\subsection{Circuit complexity theory} \label{sec-pct}

For a detailed introduction into circuit complexity theory see \cite{Vollmer1999}.
For $i\in\Nz$ we denote
by $\NC^i$ the class of all problems that can be solved by logspace-uniform Boolean circuit 
families of polynomial size and
depth $\bigO((\log n)^i)$ for inputs of length $n\in\N$, where the circuits are built from
and- and or-gates of fan-in two and negation gates.
If and- and or-gates of unbounded fan-in are allowed, one obtains $\AC^i$ and
allowing in addition also unbounded fan-in majority gates yields the class $\TC^i$. 
Logspace uniformity means that for every $n \ge 0$, the circuit for input length $n$ can be computed in logspace from $n$.
It is well known that $\NC^i \subseteq \AC^i \subseteq \TC^i \subseteq \NC^{i+1}$ for every $i \geq 0$.
Let $\NC=\bigcup_{i\in\N}\NC^i$.

Let $\sharpL$ be the class of functions $f : \{0,1\}^* \to \N$ for which there exists a nondeterministic logspace machine $\mathcal{M}$ such that
for a given input string $w\in\{0,1\}^*$, $f(w)$ is the number of accepting computation paths of $\mathcal{M}$.
It is known that $\sharpL$ is contained in functional $\TC^1$; see~\cite[Corollary~6.62 and the proof of Corollary~6.63]{Vijayaraghavan2026}.
With $\FL^{\NL}$ we denote the class of functions that can be computed with a logspace transducer equipped with an $\NL$-oracle.
It is known that $\FL^{\NL}$ is contained in functional $\AC^1$; see, e.g.,~\cite[Lemma~2.2.2]{Kausch2017} or~\cite[Section~3, p.~6]{AllenderOgihara1996}.

We will repeatedly use the following simple lemma.
\begin{lemma}\label{lem-sublist}
Given a list $(x_1,\ldots,x_k)\in(\{0,1\}^*)^k$
and a bit vector $(b_1,\ldots,b_k)\in\{0,1\}^k$, we can compute in
$\TC^0$ the sublist consisting of the $x_i$ with $b_i=1$ in increasing
order of $i$. In particular, we can remove duplicates in $\TC^0$,
retaining the first occurrence of each entry.
\end{lemma}

\begin{proof}
We first pad the strings $x_i$ to a common length.
For all $i\in[0,k]$ we compute the prefix sums
$p_i=\sum_{j=1}^i b_j\in[0,i]$ in parallel in $\TC^0$~\cite{Vollmer1999}.
The sublist has length $p_k$. For every $j\in[1,p_k]$ its $j$-th
entry is $x_i$ for the unique $i\in[1,k]$ with $b_i=1$ and $p_i=j$.
Hence we can compute all entries in $\TC^0$ by parallel comparisons
and lookups. To remove duplicates, we set $b_i=1$ if and only if
$x_i\ne x_j$ for all $j\in[1,i-1]$. These bits can be computed in
$\AC^0$ by parallel comparisons.
\end{proof}

\subsection{Straight-line programs}\label{sec-slp}

Let $\ep$ denote the empty word. An SLP over $\Sigma$ is a
context-free grammar $G=(V,\rho,S)$ with a finite set $V$ of
variables disjoint from $\Sigma$, a start variable $S\in V$
and a right-hand side mapping
$\rho:V\to (V\cup\Sigma)^*$.
For $X\in V$ we also write $X\to \rho(X)$, which we call a rule.
We require that $V$ can be ordered such that
$Y$ precedes $X$ whenever $Y\in V$ occurs in $\rho(X)$.
Thus every $X\in V$ derives a unique word $\rho^*(X) \in\Sigma^*$.
Here, $\rho^* : (V \cup \Sigma)^* \to \Sigma^*$ is the unique homomorphism with
$\rho^*(a)=a$ for $a \in \Sigma$ and $\rho^*(X) = \rho^*(\rho(X))$ for $X\in V$.
Set $\ell(u)=|\rho^*(u)|\in\Nz$ for every $u \in (V \cup \Sigma)^*$ and $\val(G)=\rho^*(S)\in\Sigma^*$.
For the union $V \cup \Sigma$ we will frequently write $\Gamma$ and use Greek letters
$\alpha,\beta,\ldots$ for elements from $\Gamma$.

We will work with SLPs $G=(V,\rho,S)$ in \emph{normal form}, where 
$\rho(X) \in (V \cup \Sigma)^2$ for all $X \in V \setminus \{S\}$ and 
$\rho(S) \in (V \cup \Sigma)^2 \cup \Sigma \cup \{\ep\}$.

\begin{lemma}
A given SLP can be transformed into an equivalent normal form SLP in $\FL^{\NL} \subseteq \TC^1$.
\end{lemma}

\begin{proof}
The construction is quite similar to the computation of the Chomsky normal form and is divided
into three stages. Let $G = (V,\rho,S)$ be the input SLP.

The first stage eliminates variables that produce the empty word except for $S$.
For this we consider the dag
$(V,E)$ with $E = \{ (X,Y) \in V \times V : Y\text{ occurs in } \rho(X) \}$.
Note that $\rho^*(X) \neq \ep$ if and only if in the dag $(V, E)$ there is a path from $X$ to a variable $Y$ such that $\rho(Y)$ contains a symbol from $\Sigma$.
This is an $\NL$-property. Hence, one can determine in $\FL^{\NL}$
the set $V_\ep = \{ X \in V : \rho^*(X) = \ep \}$. We then construct a new SLP $G' = (V', \rho',S)$
with variable set $V' = (V \setminus V_\ep) \cup \{S\}$. For $X \in V'$ we obtain
$\rho'(X)$ from $\rho(X)$ by removing all occurrences
of variables from $V_\ep$. Let $(V',E')$ be the dag for $G'$.

In the second stage we eliminate all right-hand sides from $\Sigma \cup V'$, with the only exception that $\rho'(S) \in \Sigma$ is allowed.
For this we consider the edge relation $C = \{ (X,Y) : X,Y \in V', Y = \rho'(X) \}$.
Whenever we have $(X,Y) \in C^+$ (an $\NL$-property) and 
$|\rho'(Y)| \ge 2$ then we set $\rho'(X) = \rho'(Y)$ and whenever we have $(X,Y) \in C^*$ and
$\rho'(Y) \in \Sigma$ we replace every occurrence of $X$ in a right-hand side by $\rho'(Y)$. 
If $(S,Y)\in C^*$ and $\rho'(Y)\in\Sigma$, we also set
$\rho'(S)=\rho'(Y)$.
This can again be done in $\FL^{\NL}$. Moreover, in $\FL^{\NL}$ we can also eliminate all variables that cannot be reached from
$S$.

In the final stage one has to split up right-hand sides of length at least three into right-hand sides
of length two by introducing fresh variables. This can easily be done with a logspace transducer.
\end{proof}
For the rest of the paper we only consider SLPs in normal form without mentioning the normal form explicitly.
For SLPs with a start variable we may also assume that all variables are reachable from it.
We will make use of the following simple result.

\begin{lemma}\label{lem-lengths}
Given an SLP $G=(V,\rho,S)$ over $\Sigma$, we can compute in $\TC^1$
the binary representations of $\ell(X)$ for all $X\in V$.
\end{lemma}

\begin{proof}
The cases where $\rho(S) \in \Sigma \cup \{\ep\}$ are clear. So, let us assume that
$\rho(X) \in (V \cup \Sigma)^2$ for all $X \in V$.
We show that
$(G,X)\mapsto\ell(X)$ belongs to $\sharpL \subseteq \TC^1$. Then, one can compute all numbers
$\ell(X)$ in parallel in $\TC^1$.

On input $(G,X)$ with $X\in V$ a logspace machine starts at $X$. At a
terminal symbol $a \in \Sigma$ it accepts. If $\rho(Y)=\alpha_1 \alpha_2$ with 
$\alpha_i \in V \cup \Sigma$, it nondeterministically
chooses $i\in\{1,2\}$ and continues at $\alpha_i$.
In particular, if $\rho(Y)=\alpha\alpha$, the two choices
of $i$ yield distinct computations. Storing the current symbol
and $i$ takes logarithmic space. Induction on the variable order shows
that the number of accepting computations starting at $\alpha \in V \cup \Sigma$ is $\ell(\alpha)$.
\end{proof}

\begin{lemma}\label{lem-unary-access}
Given an SLP $G=(V,\rho,S)$ over $\Sigma$ and a unary encoded number $i \geq 0$, one can 
compute in $\TC^1$ the symbol $\val(G)[i]$ if it exists.
\end{lemma}

\begin{proof}
The case where $\rho(S) \in \Sigma \cup \{\ep\}$ is clear.
By Lemma~\ref{lem-lengths} we can assume that all lengths $\ell(X)$ for $X\in V$ are computed.
Using these numbers, one can navigate in the derivation tree from the root down to the $i$-th leaf in logspace.
If $i \geq \ell(S)$ then the algorithm reports that $\val(G)[i]$ is not defined. Otherwise it starts with the pair $(S,i)$.
If the current pair is $(X,j)$ with $\rho(X) = \alpha\beta$ then the algorithm checks whether $j < \ell(\alpha)$, in which case it proceeds with 
$(\alpha,j)$. Otherwise it proceeds with $(\beta,j-\ell(\alpha))$. If the current pair is $(a,0)$ for $a \in \Sigma$ then the algorithm
outputs $a$. By storing $j$ in binary representation, the algorithm works in logspace. The test $j < \ell(\alpha)$ can also be easily
carried out in logspace using the binary representations of $j$ and $\ell(\alpha)$.
\end{proof}

Later, we will also consider SLPs without a start variable $S$. They are written as pairs $(V,\rho)$. In this situation,
we will have $\rho(X) \in (V\cup \Sigma)^2$ for all $X \in V$. 
Consider such an SLP $G=(V,\rho)$ and let $\Gamma = V \cup \Sigma$.
For an integer $s \geq 1$ we define the \emph{$s$-pruned SLP} $G_{>s}$ as follows:
Let $\Gamma_{\le s} = \{ \alpha \in \Gamma : \ell(\alpha) \leq s \}$ and $V_{>s} = \Gamma \setminus \Gamma_{\le s} \subseteq V$.
Then we define $G_{>s} = (V_{>s}, \rho\rest_{V_{>s}})$ over
the terminal alphabet $\Gamma_{\le s}$.

The \emph{$s$-pruned derivation tree} $T_{>s,X}$ of a variable $X \in V$ is a binary tree whose nodes are labelled with variables or terminals. In addition,
we assign to every node $v$ an interval $I_v \subseteq [0,\ell(X))$. The root $r$ is labelled with $X$ and $I_r = [0,\ell(X))$.
Now assume that $v$ is a node of $T_{>s,X}$ labelled with $\alpha \in \Gamma$. If $\alpha \in \Gamma_{\le s}$ then $v$ is a leaf. If $\alpha \in V_{>s}$ then
$\rho(\alpha)=\alpha_1 \alpha_2$. Then $v$ has a left child $v_1$ labelled with $\alpha_1$ and a right child $v_2$ labelled with $\alpha_2$. If $I_v = [i,j)$ then 
 $I_{v_1} = [i, i+\ell(\alpha_1))$ and $I_{v_2} = [i+\ell(\alpha_1), j)$. Moreover, the position $i+\ell(\alpha_1)$ is called the 
\emph{cut} of $v$. Inductively, we get $|I_v| = \ell(\alpha)$ for every $\alpha$-labelled node $v$. In particular, for every leaf $v$ we have
$|I_v| \leq s$. Also note that every tree $T_{>s,X}$ has height at most $|V|$.

For a word $w\in \Gamma^*$ we define
\[ \Blocks(w)=\{\Int{\ell(u)}{\ell(u\alpha)}:u\in \Gamma^*,\,\alpha\in \Gamma,\,
\text{$u\alpha$ is a prefix of $w$}\}.\]
We call the elements of $\Blocks(w)$ the \emph{blocks} of $w$.
For a prefix $u\alpha$ of $w$ with $u\in \Gamma^*$ and $\alpha\in \Gamma$, we call
$\alpha$ the \emph{label} of the block $\Int{\ell(u)}{\ell(u\alpha)}$.
Since $\ell(\alpha)\ge 1$ for every $\alpha\in \Gamma$, $\Blocks(w)$ is a partition
of $\Int{0}{\ell(w)}$ and each block has a unique label in $w$.
A block with label $\alpha$ has size $\ell(\alpha)$. Distinct blocks may have
the same label. We call $i\in[0,\ell(w)]$ a \emph{block boundary} of $w$ if $i=0$
or $\Int{j}{i}\in\Blocks(w)$ for some $j\in\Int{0}{i}$. Thus the
block boundaries of $w$ are precisely the positions $\ell(u)$ for
$u\in \Gamma^*$ a prefix of $w$. In particular, $0$ is the only block boundary of $\ep$.

For $s\ge 1$ we define the morphism $\front_s:\Gamma^*\to \Gamma_{\le s}^*$ by
$\front_s(\alpha)=\alpha$ for $\alpha\in \Gamma_{\le s}$ and
$\front_s(X)=\front_s(\rho(X))$ for $X\in V_{>s}$.
For $w\in \Gamma^*$ we call $\front_s(w)$ the \emph{$s$-frontier} of $w$ 
and set $\Blocks_s(w)=\Blocks(\front_s(w))$.
Since $\rho^*(\front_s(w))=\rho^*(w)$ and $\ell(\alpha)\le s$ for every
$\alpha\in \Gamma$ occurring in $\front_s(w)$, $\Blocks_s(w)$ is a partition
of $\Int{0}{\ell(w)}$ into intervals of size at most $s$.
Note that $\front_s(X)$ is the word derived from $X$ in $G_{>s}$, which is 
 the left-to-right concatenation of the leaf labels of $T_{>s,X}$.

\section{The setup}\label{sec-setup}

Fix the two input SLPs $G_1$ and $G_2$ 
over the terminal alphabet $\Sigma$.
Let $w_i = \val(G_i)$ for $i \in \{1,2\}$. For the purpose of proving Theorem~\ref{thm-main}, the case where $w_1 \in \Sigma^{\le 1}$ or $w_2 \in \Sigma^{\le 1}$ is easy.
If, for instance, $w_1 = \ep$ and $w_2 \neq \ep$, then the output in Theorem~\ref{thm-main} is $k = 0$ and $(a_1, a_2) = (\#, a)$, where $a$
is the first symbol of $w_2$. By Lemma~\ref{lem-unary-access} one can compute $a$ in logspace from $G_2$. Hence, in what follows, we can assume that
$|w_i| \geq 2$ for $i \in \{1,2\}$. In the following we consider the disjoint union of the SLPs $G_1$ and $G_2$. It is an SLP $G$ without
a start variable. Its set of variables is the disjoint union of the variable sets of $G_1$ and $G_2$ and the right-hand side of a variable $X$ of $G_i$
is defined in $G$ as in $G_i$.

Let $n\in\N$ be the smallest power of two such that $n\ge64$ and
$G$ has at most $n/8$ variables. Up to a fixed constant factor, $n$ is bounded by the input length.
We can compute the binary representation of $n$ from $G$ in logarithmic space.
We define $N,m,q_0,M\in\N$ by
\begin{equation}
 N=2^{n/8},\qquad m=2^{10}n, \qquad q_0 =2m(2n+1), \qquad  M=2mN.
 \label{eq-const}
\end{equation}
The SLP $G_i$ has at most $n/8-1$ variables since $G_{3-i}$ has at least one variable.
Hence, we have $|w_i|\leq 2^{n/8-1} < N$ for $i\in\{1,2\}$. 

 The set of \emph{scales} is
\begin{equation}\label{eq:scales}
 \Sc=\{2^i:i\in[0,n/8]\}.
\end{equation} 
Note that $N = 2^{n/8}$ is the largest scale.

We extend $G$ to an SLP over $\Al$,
which we again denote by $G=(V,\rho)$. It contains two variables
$S_1,S_2\in V$ with $\rho^*(S_i)=\#^M w_i \#^M$ for $i\in\{1,2\}$.
For this we add the $\log M=n/8+\log n+11$ rules $X_1\to\#\#$
and $X_{i+1}\to X_iX_i$ for $i\in[1,\log M-1]$ with fresh variables
$X_i$, and four additional rules for producing $\#^M w_1\#^M$ and
$\#^M w_2\#^M$. This can be done in logspace.

By Lemma~\ref{lem-lengths} we can compute the binary representations
of all lengths $\ell(X)$ for $X\in V$ in $\TC^1$.
In the following, we assume that $G$ and the binary representations
of $n$ and all lengths $\ell(X)$ for $X\in V$ are implicit inputs
to all algorithms and circuits. Since $\ell(S_1)\ge N=2^{n/8}$,
the input length is then at least $n/8$.

Let $\Gamma=V\cup\Al$. We can restrict $\Sigma$ to the letters
occurring in the two input SLPs. Thus $|\Sigma|\le n/4$ and
$|\Gamma|\le n/8+\log M+4+n/4+1=n/2+\log n+16\le n$
since $n\ge64$.

\section{Contexts}\label{sec-front}

Fix $s\in\Sc$.
Let $\CG_s$ be the set of all pairs $g=(v,w)\in \Gamma_{\le s}^+\times \Gamma_{\le s}^+$ with the following properties:
\begin{itemize}
\item $vw$ is a factor of $\front_s(S_i)$ for some $i\in\{1,2\}$,
\item $\ell(v),\ell(w)\ge m s$,
\item $\ell(v')<ms$ for every proper suffix $v'$
of $v$ and 
\item $\ell(w')<ms$ for every proper prefix $w'$ of $w$.
\end{itemize}
We call $g=(v,w)$ a \emph{context}. Its centre is the block boundary $\ell(v)$
of $vw$, i.e., the gap between the prefix $\rho^*(v)$ and the suffix
$\rho^*(w)$ of $\rho^*(vw)$. For $g=(v,w)\in\CG_s$ let $\hat{g}\in\Al^+$
be the word $\rho^*(vw)$ with positions $\Int{-\ell(v)}{\ell(w)}$, i.e.,
\begin{eqnarray} \label{eq:gap-i}
\hat{g}[i]=\rho^*(vw)[\ell(v)+i]
\end{eqnarray} 
for $i\in\Int{-\ell(v)}{\ell(w)}$. 

\begin{figure}[t]
\centering
\begin{tikzpicture}[x=3.18mm,y=1mm,font=\small,
    group/.style={decorate,decoration={brace,amplitude=1.4mm}},
    measure/.style={line width=.5pt,>={Stealth[length=1.8mm]}}]
  \definecolor{context}{RGB}{26,83,115}
  \definecolor{offset}{RGB}{163,53,22}
  \node[left=2mm] at (0,25) {$g=(v,w)$};
  \node[left=2mm] at (0,3) {$\front_s(vw)$};
  \fill[black!4] (0,22) rectangle (40,28);
  \fill[context!15] (15,0) rectangle (35,6);
  \foreach \p in {2,4,10,12,14,16,18,20,22,24,26,28,32,34,36,38}
    \draw[black!60] (\p,22) -- (\p,28) (\p,0) -- (\p,6);
  \foreach \p in {1,3,11,13,15,19,21,25,27,33,35,39}
    \draw[black!60] (\p,0) -- (\p,6);
  \foreach \p in {7,17,23,30,37}
    \foreach \q in {3,25} \node at (\p,\q) {$\cdots$};
  \draw (0,22) rectangle (40,28) (0,0) rectangle (40,6);
  \draw[context,thick] (15,0) rectangle (35,6);
  \draw[group] (0,29) -- (19.8,29);
  \draw[group] (20.2,29) -- (40,29);
  \foreach \p/\lab in {0/{-\ell(v)},10/v,20/0,30/w,40/{\ell(w)}}
    \node[anchor=base] at (\p,32.4) {$\lab$};
  \draw[thick] (20,30) -- (20,21.3);
  \draw[densely dashed] (20,21.3) -- (20,6);
  \draw[black!60] (0,21.3) -- (0,6.7) (40,21.3) -- (40,6.7);
    \draw[measure,<->] (0,13) -- (10,13)
    node[midway,fill=white,inner sep=.8mm] {$ms$};
  \draw[measure,<->] (30,13) -- (40,13)
    node[midway,fill=white,inner sep=.8mm] {$ms$};
  \draw[blue,line width=1.2pt] (10,13) -- (30,13);
  \draw[measure,<->] (0,18) -- (20,18)
    node[midway,fill=white,inner sep=1mm] {$\ell(v)$};
  \draw[measure,offset,->] (20,18) -- (25,18)
    node[midway,fill=white,inner sep=.8mm] {$a$};
  \draw[offset,line width=1.1pt] (25,19.5) -- (25,-.7);
  \fill[offset] (25,13) circle[radius=.85mm];
  \draw[group] (14.8,-1) -- (0,-1) node[midway,below=1.4mm] {$x$};
  \draw[group,context] (24.8,-1) -- (15.2,-1) node[midway,below=1.4mm] {$v'$};
  \draw[group,context] (34.8,-1) -- (25.2,-1) node[midway,below=1.4mm] {$w'$};
  \draw[group] (40,-1) -- (35.2,-1) node[midway,below=1.4mm] {$y$};
  \draw[context] (15,-7) -- (15,-9) -- (35,-9) -- (35,-7);
  \node[context,fill=white,inner sep=1mm] at (25,-9) {$g_{s,a}=(v',w')$};
\end{tikzpicture}
\caption{The blue horizontal segment represents $[ms-\ell(v),\ell(w)-ms]$.
The $s$-block boundaries of $g$ in this interval form $\partial_s g$.
The red dot marks the position $a=\ell(z)-\ell(v)\in\partial_s g$
of the block boundary after $z=xv'$ in $\front_s(vw)$.
In the lower row the labels of the shaded blocks to the left and
right of $a$ form $v'$ and $w'$, respectively. On each side the
shading extends to the first block boundary at distance at least $ms$
from $a$.}
\label{fig-boundary}
\end{figure}
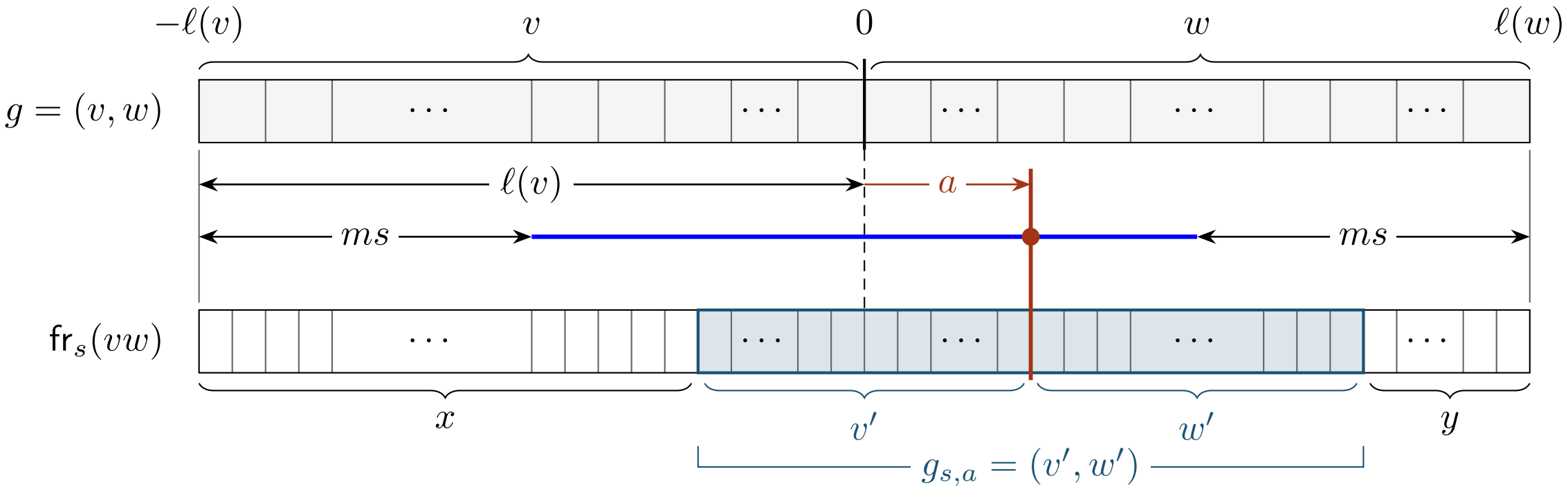

Let $s,t\in\Sc$ with $s\le t$ and let $g=(v,w)\in\CG_t$. Since
$\front_s(\front_t(\alpha))=\front_s(\alpha)$ for all $\alpha\in\Gamma$, every
factorization $\front_t(S_i)=xvwy$ with $i\in\{1,2\}$ and $x,y\in\Gamma^*$
yields $\front_s(S_i)=\front_s(x)\front_s(vw)\front_s(y)$.
We call $\front_s(vw)$ the \emph{$s$-frontier} of $g$.
For $I\in\Blocks_s(vw)$ we call $-\ell(v)+I$ an \emph{$s$-block} of $g$
and give it the label of $I$ in $\front_s(vw)$. The $s$-block boundaries
of $g$ are the endpoints of its $s$-blocks, i.e., the positions
$\ell(z)-\ell(v)$ where $z\in\Gamma^*$ is a prefix of $\front_s(vw)$.
The blocks and block boundaries of $g \in \CG_t$ are the $t$-blocks
and $t$-block boundaries of $g$, respectively.
We define
\begin{equation} \label{eq:partial}
\partial_s g=\{a\in[ms-\ell(v),\ell(w)-ms]:
\text{$a$ is an $s$-block boundary of $g$}\}.
\end{equation}
Note that $0 \in \partial_s g$.
For $a\in\partial_s g$ let $g_{s,a}=(v',w')\in\CG_s$ be the unique context
such that $\front_s(vw)=xv'w'y$ and $\ell(xv')=\ell(v)+a$ for some $x,y\in\Gamma^*$.
For the corresponding word $\hat{g}_{s,a}\in\Al^+$ we thus have
\begin{equation} \label{eq:g_sa}
\hat{g}_{s,a}[i]=\hat{g}[a+i]
\end{equation}
for every position $i$ of $\hat{g}_{s,a}$. Figure~\ref{fig-boundary} illustrates the case $a>0$.

\begin{lemma}
For $s,t \in \Sc$ with $s<t$, $g=(v,w) \in \CG_t$ and $x\in\Z$ with $|x|\le mt/4$ we have
\begin{equation}
 x-s<\lfloor x\rfloor_{\partial_s g}\le x.
 \label{eq-beta}
\end{equation}
\end{lemma}

\begin{proof}
Since $s,t\in\Sc$ are powers of two and $s<t$, we have $s\le t/2$.
Together with $|x|\le mt/4$ this gives
$|x|+(m+2)s\le mt/4+(m+2)t/2=(3m/4+1)t\le mt$.
Since $\ell(v),\ell(w)\ge mt$, we obtain
$\min\{\ell(v)+x,\ell(w)-x\}\ge mt-|x|\ge (m+2)s$.
Let $z\in\Gamma^*$ be the longest prefix of $\front_s(vw)$ with
$\ell(z)\le\ell(v)+x$. Since every block of $\front_s(vw)$ has size at most $s$, we have
$ms\le\ell(v)+x-s<\ell(z)\le\ell(v)+x\le\ell(vw)-ms$.
Hence $\ell(z)-\ell(v)\in\partial_s g$. By the choice of $z$,
$\lfloor x\rfloor_{\partial_s g}=\ell(z)-\ell(v)\in(ms-\ell(v),\ell(w)-ms]$.
\end{proof}

\begin{lemma}\label{lem-front}
The following holds:
\begin{enumerate}[\rm (a)]
\item For every $s\in\Sc$, $X\in V$ and every interval
$I\subseteq\Int{0}{\ell(X)}$ with $|I|\le s$ we have
$\bigl|\{I'\in\Blocks_s(X):I\cap I'\ne\emptyset\}\bigr|\le 2n+1$.
\item For all $s\in\Sc$ we have
$|\CG_s|\le 4mn(2n+1)+n=\bigO(n^3)$.
\item We can compute in $\TC^1$ the sets $\CG_s$ for all $s\in\Sc$
and all words $\front_s(vw)$ with $s,t\in\Sc$, $1\le t/s\le m^2$
and $(v,w)\in\CG_t$.
\end{enumerate}
\end{lemma}

\begin{proof}
Fix $s\in\Sc$ and $X\in V$. Let $k=|\front_s(X)|$ and let
$0=b_0<b_1<\cdots<b_k=\ell(X)$ be the block boundaries of
$\front_s(X)$. Then $\Blocks_s(X)=\{\Int{b_i}{b_{i+1}}:i\in\Int{0}{k}\}$
and the label of $\Int{b_i}{b_{i+1}}$ is $\front_s(X)[i]$ for
$i\in\Int{0}{k}$. Consider the $s$-pruned derivation tree $T_{>s,X}$ of $X$.
It has $k$ leaves that we identify with the numbers $0, 1, \ldots, k-1$ from left to right.
For every $i\in\Int{0}{k}$ we have $I_i=\Int{b_i}{b_{i+1}}$.
For $i\in[1,k-1]$ let $v_i$ be the lowest common
ancestor of the leaves $i-1$ and $i$. The cut of $v_i$ is $b_i$ since
leaf $i$ is the leftmost leaf below its right child. In particular, the nodes
$v_i$ are pairwise distinct.

To show (a),
let $I\subseteq\Int{0}{\ell(X)}$ be a nonempty interval with $|I|\le s$.
For $x\in I$ let $P_x$ be the set of nodes on the path in $T_{>s,X}$
from the root to the leaf $i\in\Int{0}{k}$ with $x\in I_i$. Since the labels on this path
are pairwise distinct, $|P_x|\le|\Gamma|\le n$.
Exactly one block contains $\min I$. The other blocks intersecting $I$ are
precisely the blocks $\Int{b_i}{b_{i+1}}$ with $i\in[1,k-1]$ and
$\min I<b_i\le\max I$. For each such $i$ we have
$b_i-1,b_i\in I\cap I_{v_i}$ and $|I_{v_i}|>s\ge |I|$. Hence
$\min I\in I_{v_i}$ or $\max I\in I_{v_i}$, i.e., $v_i\in P_{\min I}\cup P_{\max I}$.
Thus at most $1+|P_{\min I}\cup P_{\max I}|\le 2n+1$ blocks intersect $I$, which shows (a).

For (b) we use the argument of the $mk$-lemma from~\cite[Lemma~3]{CharikarEtAl2005}.
For $(v,w)\in\CG_s$ fix an occurrence of $vw$ in $\front_s(S_j)$
with $j\in\{1,2\}$. Let $k=|\front_s(S_j)|$ and denote the block
boundaries of $\front_s(S_j)$ by $0=b_0<b_1<\cdots<b_k=\ell(S_j)$.
Let $b_h$ with $h\in[1,k-1]$ be the block boundary between $v$ and $w$.
The labels of the blocks in $\Blocks_s(S_j)$ meeting
$\Int{b_h-ms}{b_h}$ form $v$ and those of the blocks meeting
$\Int{b_h}{b_h+ms}$ form $w$. Indeed, for every proper suffix $v'$ of
$v$ and every proper prefix $w'$ of $w$ we have $\ell(v')<ms\le\ell(v)$
and $\ell(w')<ms\le\ell(w)$. Partitioning
$\Int{b_h-ms}{b_h+ms}$ into $2m$ intervals of size $s$ and applying
(a) gives $|vw|\le 2m(2n+1) = q_0$ with $q_0$ from \eqref{eq-const}.

Let $Y\to\alpha_1\alpha_2$ with $Y\in V_{>s}$ and $\alpha_1,\alpha_2\in\Gamma$ be the rule of $G_{>s}$
applied at the lowest common ancestor in $T_{>s,S_j}$ of the first and last leaves
of the fixed occurrence of $vw$.
Its cut $b_i$ ($i\in[1,k-1]$) lies inside the fixed occurrence of $vw$, so
$d :=h-i\in[-q_0,q_0]$.
The variable $Y$ and $d$ determine the factorization $\front_s(Y)=xy$ with
$x,y\in\Gamma^*$ and $|x|=|\front_s(\alpha_1)|+d$. Now $v$ is the shortest
suffix of $x$ with $\ell(v)\ge ms$ and $w$ is the shortest prefix
of $y$ with $\ell(w)\ge ms$. Hence
$|\CG_s|\le n(2q_0+1)=4mn(2n+1)+n=\bigO(n^3)$.

For (c) we first apply Lemma~\ref{lem-lengths} to the
SLP $G$ to compute $\ell(X)$ for all $X\in V$ in $\TC^1$.
Using these numbers, we obtain in parallel for each $s\in\Sc$ the
$s$-pruned SLP $G_{>s}$. For each $s \in \Sc$ we can determine the variables reachable from $S_1$ or
$S_2$ in $G_{>s}$ in $\AC^1$ since reachability belongs to $\NL$.
For every $X\in V_{>s}$ we compute the prefix and suffix
of $\front_s(X)$ of length $\min\{q_0, |\front_s(X)|\}$ by applying
Lemma~\ref{lem-unary-access} in parallel to $G_{>s}$ with start
variable $X$ and to the SLP obtained by reversing every right-hand side. 
Reversing the prefix obtained in the second case gives the desired suffix. For $\alpha\in\Gamma_{\le s}$ we have
$\front_s(\alpha)=\alpha$.

For each rule $Y\to\alpha_1\alpha_2$ of $G_{>s}$ with $Y$ reachable
from $S_1$ or $S_2$ let $z_1,z_2\in\Gamma_{\le s}^+$ be the suffix
of $\front_s(\alpha_1)$ and the prefix of $\front_s(\alpha_2)$
computed above. For all $d\in[-|z_1|,|z_2|]\subseteq[-q_0,q_0]$
we compute in parallel the factorization $z_1z_2=x'y'$ with
$x',y'\in\Gamma_{\le s}^*$ and
$|x'|=|z_1|+d$. If $\ell(x'),\ell(y')\ge ms$, we determine $v$ and
$w$ as in (b) with $x'$ and $y'$ in place of $x$ and $y$.
Then $(v,w)\in\CG_s$ since $z_1z_2$ is a factor of $\front_s(S_1)$
or $\front_s(S_2)$.

To show that all $(v,w) \in \CG_s$ are obtained in this way, fix an occurrence of $vw$ for $(v,w)\in\CG_s$ and
choose $Y\to\alpha_1\alpha_2$, $b_i$ and $b_h$ as in (b). Since $b_i$ lies inside
this occurrence and $|vw|\le q_0$, the whole occurrence lies in $z_1z_2$ with $z_1$ and $z_2$ determined 
as in the previous paragraph.
Exactly $|z_1|+h-i$ symbols of $z_1z_2$ precede the occurrence
of $w$. Hence we obtain $(v,w)$ for $d=h-i$.

For $s,t\in\Sc$ with $1\le t/s\le m^2$ and $\alpha\in\Gamma_{\le t}$,
we claim that $|\front_s(\alpha)|\le m^2(2n+1)$. For $\alpha\in\Al$ this is clear.
If $\alpha\in V$, partition $\Int{0}{\ell(\alpha)}$ into at most $m^2$ intervals
of size at most $s$ and apply (a) at scale $s$. 
 Hence we can compute $\front_s(\alpha)$ using Lemma~\ref{lem-unary-access}
 and obtain $\front_s(vw)$ by concatenation for every $(v,w)\in\CG_t$.

We process all scales and all pairs of scales with $1\le t/s\le m^2$
in parallel. All computed lists have polynomial length by (a) and (b). Concatenation
and the above tests can be performed in $\TC^0$ by prefix sums,
comparisons and parallel lookups. By Lemma~\ref{lem-sublist} we can
remove duplicate contexts in $\TC^0$.
\end{proof}

For $i\in\{1,2\}$ let $S'_i\in V$ be the copy in $G$ of the start variable of $G_i$. Hence $\rho^*(S'_i) = w_i$.
Recall that $\rho^*(S_i) = \#^M w_i \#^M$.
Since $\ell(S'_i)=|w_i|\le N$ and $M>N$, the interval
$\Int{M}{M+|w_i|}$ is a block of $\front_N(S_i)$ with label $S'_i$.
The two components of the context at $M$ are the sequences of labels
of the blocks meeting $\Int{M-mN}{M}$ and $\Int{M}{M+mN}$,
respectively. In the following lemma, we write $T_j$ for the tree $T_{>1,S_j}$. This is the ordinary derivation tree rooted in $S_j$.

\begin{lemma}\label{lem-repeat}
Let $k\in\N$ and let $I$ be an interval of $(4n+2)k$ positions
in $w=\rho^*(S_j)$ for some $j\in\{1,2\}$. There exist cuts $b_1,b_2\in I$
of internal nodes of $T_j$ and $a\in\{-k,0\}$ with
\begin{itemize}
\item $b_2-b_1\ge k$,
\item $\Int{b_i+a}{b_i+a+k}\subseteq I$ for $i\in\{1,2\}$, and
\item $w[b_1+a,b_1+a+k-1]=w[b_2+a,b_2+a+k-1]$.
\end{itemize}
For every $s\in\Sc$ with $s\le k$, $b_1$ and $b_2$ are block boundaries
of $\front_s(S_j)$ and the sequence of labels of the blocks in
$\Blocks_s(S_j)$ meeting $\Int{b_i+a}{b_i+a+k}$ is the same for
$i=1$ and $i=2$.
\end{lemma}
\begin{proof}
Split $I$ into $2n+1$ consecutive intervals $J_1, \ldots, J_{2n+1}$ of size $2k$. For each $i \in [1,2n+1]$
let $v_i$ be the lowest node of $T_j$ with
$J_i\subseteq I_{v_i}$. Let $b_i$ be the cut of $v_i$. Then $b_i-1,b_i\in J_i$, since otherwise $J_i$ would be contained in the interval of one of the two children of $v_i$, contradicting the choice of $v_i$. Let $d_i=\ell$ if $[b_i-k,b_i)\subseteq J_i$ and $d_i=r$ otherwise (in which case we have $[b_i,b_i+k)\subseteq J_i$)
and let $X_i$ be the variable labelling $v_i$.
Since $|V|\le n$, there are $i < i'$ with $X_i = X_{i'} =:X$ and $d_i = d_{i'} =: d$.
Let $a=-k$ if $d=\ell$ and $a=0$ otherwise.
Then, the intervals $\Int{b_i+a}{b_i+a+k}$ and $\Int{b_{i'}+a}{b_{i'}+a+k}$ are contained in $I$ and are
disjoint. The latter implies $b_{i'}-b_i\ge k$.

Let $\rho(X)=\alpha_1 \alpha_2$ and $s\in\Sc$ with $s\le k$. Since $\ell(X)\ge 2k>s$, we have
$X\in V_{>s}$. Thus $v_i$ and $v_{i'}$ are internal nodes of $T_{>s,S_j}$ and
their cuts are block boundaries of $\front_s(S_j)$. If $d=\ell$, then 
$w[b_i+a,b_i+a+k-1]=w[b_{i'}+a,b_{i'}+a+k-1]$ 
is the suffix of $\rho^*(\alpha_1)$ of length $k$.
For each $l\in\{i,i'\}$ the labels of the blocks in $\mathcal B_s(S_j)$ that intersect
$\Int{b_l-k}{b_l}$ form the shortest suffix $u\in\Gamma^+$ of
$\front_s(\alpha_1)$ with $\ell(u)\ge k$. If $d=r$, then $w[b_i+a,b_i+a+k-1]=w[b_{i'}+a,b_{i'}+a+k-1]$ is
the prefix of $\rho^*(\alpha_2)$ of length $k$ and the labels of the
blocks in $\mathcal B_s(S_j)$ that intersect $\Int{b_l}{b_l+k}$ form the shortest prefix
$v\in\Gamma^+$ of $\front_s(\alpha_2)$ with $\ell(v)\ge k$. We obtain the statement of the lemma
by setting $b_1 = b_i$ and $b_2 = b_{i'}$.
\end{proof}

\section{Tests and test lists}\label{sec-reduce}

In Theorem~\ref{thm-main}
we want to find the first mismatch of $w_1\#$ and $w_2\#$, if it exists. We do this
by comparing shorter factors of the padded words $\rho^*(S_1)$ and
$\rho^*(S_2)$. We call these comparisons tests and specify when a list
of tests determines the position of the first mismatch and the ordered
pair of letters at this position. We show how to replace each test by a
list of tests at a smaller scale (Lemma~\ref{lem-product}) and then shorten the resulting list by
retaining at most three tests per pair of contexts
(Lemmas~\ref{lem-selection-size} and~\ref{lem-shorten}).

Let $I\subseteq\Z$ be a finite interval. A \emph{comparison}
on $I$ is a mapping $\gamma:I\to\Al^2$. We define
$\mu(\gamma)=\min\{x\in I:\gamma(x)\notin\{(a,a):a\in\Al\}\}
\in I\cup\{\infty\}$, where $\min\emptyset=\infty$.
We use $x<\infty$ and
$x+\infty=\infty-x=\infty$ for $x\in\Z$. If $\mu(\gamma)<\infty$, let
$\pi(\gamma)=\gamma(\mu(\gamma))\in\Al^2$. Thus $\mu(\gamma)$ is the position of the
first mismatch and $\pi(\gamma)$ is the ordered pair of letters
at this position.

Recall $m$ from \eqref{eq-const}.  For $s\in\Sc$ we define the intervals
\begin{equation} \label{eq:IsDeltas}
\Lambda_s=[-ms/2,ms/2], \qquad \Delta_s=[-4s,4s].
\end{equation}
For contexts $g,h\in\CG_s$ and $d\in\Delta_s$ define the comparison
$\gamma_s[g,h,d]:\Lambda_s\to\Al^2$ by
\begin{equation} \label{eq:gamma_s}
 \gamma_s[g,h,d](x)=(\hat{g}[x],\hat{h}[x+d]),
\end{equation} 
where $\hat{g}[x]$ and $\hat{h}[x+d]$ are defined according to \eqref{eq:gap-i}.
Note that $x, x+d \in [-ms,ms)$ for $x \in \Lambda_s$ since $m/2+4<m$. Hence, 
$\hat{g}[x]$ and $\hat{h}[x+d]$ are well-defined.

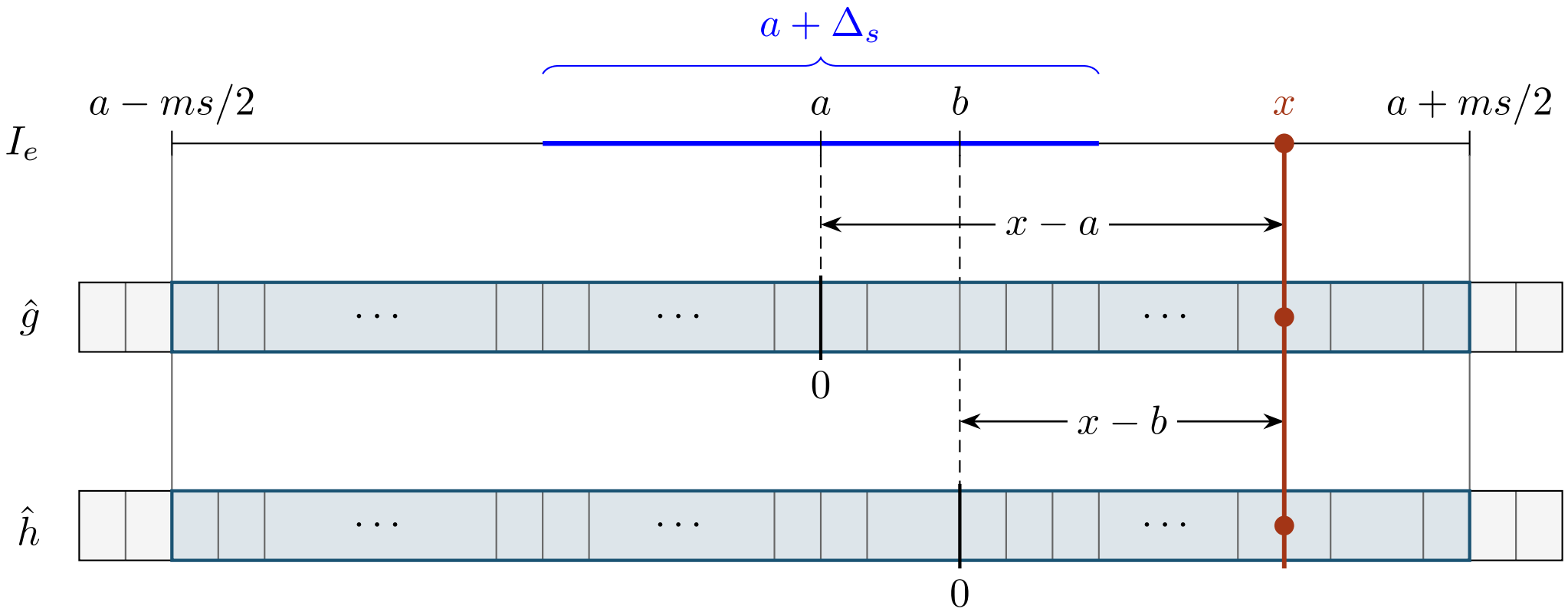
\begin{figure}[t]
\centering
\begin{tikzpicture}[x=1mm,y=1mm,font=\small,
    group/.style={decorate,decoration={brace,amplitude=1.4mm}},
    measure/.style={line width=.5pt,>={Stealth[length=1.8mm]}}]
  \definecolor{context}{RGB}{26,83,115}
  \definecolor{offset}{RGB}{163,53,22}
  \node[left=2mm] at (0,36) {$I_e$};
  \draw (8,36) -- (120,36);
  \draw[blue,line width=1.2pt] (40,36) -- (88,36);
  \foreach \p/\lab in {8/{a-ms/2},64/a,76/b,120/{a+ms/2}} {
    \draw (\p,34.9) -- (\p,37.1);
    \node[anchor=base] at (\p,38.5) {$\lab$};
  }
  \draw[group,blue] (40,42) -- (88,42)
    node[midway,above=1.4mm] {$a+\Delta_s$};
  \node[anchor=base,offset] at (104,38.5) {$x$};
  \draw[black!60] (8,35) -- (8,3) (120,35) -- (120,3);
  \draw[densely dashed] (64,35) -- (64,24) (76,35) -- (76,6);
  \foreach \y/\word/\origin in {18/g/64,0/h/76} {
    \begin{scope}[yshift=\y mm]
      \node[left=2mm] at (0,3) {$\hat{\word}$};
      \fill[black!4] (0,0) rectangle (128,6);
      \fill[context!15] (8,0) rectangle (120,6);
      \foreach \p in {4,12,16,36,40,44,60,64,68,76,80,84,88,100,108,116,124}
        \draw[black!60] (\p,0) -- (\p,6);
      \foreach \p in {26,52,94}
        \node at (\p,3) {$\cdots$};
      \draw (0,0) rectangle (128,6);
      \draw[context,thick] (8,0) rectangle (120,6);
      \draw[thick] (\origin,6.6) -- (\origin,-.7);
      \node[below=.4mm] at (\origin,0) {$0$};
    \end{scope}
  }
  \draw[measure,<->] (64,29) -- (104,29)
    node[midway,fill=white,inner sep=.8mm] {$x-a$};
  \draw[measure,<->] (76,12) -- (104,12)
    node[midway,fill=white,inner sep=.8mm] {$x-b$};
  \draw[offset,line width=1.1pt] (104,36) -- (104,-.7);
  \foreach \y in {36,21,3} \fill[offset] (104,\y) circle[radius=.85mm];
\end{tikzpicture}
\caption{A test $e=(g,h,a,b)$ with $a<b<x$. The origins $a$ and $b$
are aligned with position~$0$ in $\hat{g}$ and $\hat{h}$, respectively.
The blue segment represents $a+\Delta_s$, shown enlarged within $I_e=a+\Lambda_s$.
The red line marks the letters $\hat{g}[x-a]$ and $\hat{h}[x-b]$.}
\label{fig-test}
\end{figure}

For $s\in\Sc$ we define the set $\Et_s$ of all \emph{tests} at scale $s$ by
\[
 \Et_s=\{(g,h,a,b)\in\CG_s^2\times\Z^2:a-b\in\Delta_s\}.
\]
For $e=(g,h,a,b)\in\Et_s$ we write $g_e=g$, $h_e=h$,
$a_e=a$ and $b_e=b$.
We call $a$ and $b$ the \emph{origins} of $e$.
The interval of $e$ is $I_e=a+\Lambda_s$ and the comparison of $e$ is $\gamma_e:I_e\to\Al^2$ with
\begin{equation}
 \gamma_e(x)=(\hat{g}[x-a],\hat{h}[x-b]).
 \label{eq-test}
\end{equation}
Note that for $x\in I_e$ we have $x-a\in \Lambda_s$ and
$x-b=(x-a)+(a-b)\in[-ms/2-4s,ms/2+4s]\subseteq\Int{-ms}{ms}$.
Hence $\hat{g}[x-a]$ and $\hat{h}[x-b]$ are defined.
Also note that 
\begin{equation} \label{eq:gamma_e-gamma_s}
\gamma_e(y+a)=\gamma_s[g,h,a-b](y)
\end{equation}
 for every $y \in \Lambda_s$.
Set $\mu_e=\mu(\gamma_e)$ and, if $\mu_e<\infty$, $\pi_e=\pi(\gamma_e)$.
Figure~\ref{fig-test} illustrates~\eqref{eq-test} for
$a<b<x$. 

For $s\in\Sc$ we call the elements of $\Et_s^*$ \emph{test lists
at scale} $s$. We write $\tests=e_1\cdots e_l$ with $l\in\Nz$ and
number the positions in $\tests$ from $1$ to $l$.
When considering a single list we write, for $i\in[1,l]$,
$e_i=(g_i,h_i,a_i,b_i)$,
$I_i=I_{e_i}=a_i+\Lambda_s$, $\gamma_i=\gamma_{e_i}$, $\mu_i=\mu_{e_i}$ and, if $\mu_i<\infty$,
$\pi_i=\pi_{e_i}$. The length of $L$ is $|L|=l$.
A \emph{sublist} of $L$ is obtained by deleting zero or more $e_i$
without changing the order of the remaining tests.

For a comparison $\gamma:I\to\Al^2$ and $A\subseteq I$
let $\Rep_s(\gamma,A)$ be the set of all test lists
$\tests=e_1\cdots e_l\in\Et_s^*$ satisfying the following two conditions.
\begin{enumerate}[(A)] 
\item \label{point-A} For all $i\in[1,l]$ we have $I_i\subseteq I$ and
$\mu_i\ge\mu(\gamma)$. If $\mu_i=\mu(\gamma)<\infty$, then $\pi_i=\pi(\gamma)$.
\item  \label{point-B} If $\mu(\gamma)\in A$, then there exists $i\in[1,l]$
with $\mu_i=\mu(\gamma)$ and $\mu_i-a_i\in\Delta_s$.
\end{enumerate}

The following lemma explains the purpose of conditions~\eqref{point-A}
and~\eqref{point-B}. We use two particular contexts at scale $N$.
By construction of the padded SLP in Section~\ref{sec-setup}, we have
\[ \front_N(S_i) \, = \, X_{n/8}^{2m}\, S'_i \, X_{n/8}^{2m},
\]
where $\rho^*(S'_i)=w_i$.
Moreover, as argued in Section~\ref{sec-setup}, we have $|w_i|\le 2^{n/8-1}<N$.
It follows that $\ell(X_{n/8})=N$
and $\ell(S'_i \, X_{n/8}^{m-1})=|w_i|+(m-1)N<mN\le\ell(S'_i X_{n/8}^m)$.
Thus, 
\begin{equation} \label{eq:context-c_1-c_2}
c_i \,=\, (X_{n/8}^m,\, S'_i \,X_{n/8}^m)\in\CG_N
\end{equation}
for $i\in\{1,2\}$ is a context at the largest scale $N$.

\begin{lemma}\label{lem-output}
Set $\gamma=\gamma_N[c_1,c_2,0]$. Given a test list
$\tests \in \Rep_1(\gamma,\Delta_N)$,
we can compute the output of Theorem~\ref{thm-main} in $\TC^0$.
\end{lemma}

\begin{proof}
Let $\tests=e_1\cdots e_l\in\Rep_1(\gamma,\Delta_N)$ with $e_i = (g_i,h_i,a_i,b_i)$.
For every $i\in[1,l]$ and $x\in\Int{0}{N}\cap(a_i+\Delta_1) \subseteq a_i+\Lambda_1 = I_i$
we compute $\gamma_i(x)$. Since $\Delta_1=[-4,4]$, there are
at most nine such positions $x$ per test $e_i$. As $\Gamma_{\le 1}=\Al$,
we have $g_i, h_i \in \Al^+ \times \Al^+$. This allows us to compute 
all $\gamma_i(x)=(\hat{g}_i[x-a_i],\hat{h}_i[x-b_i])$ in $\TC^0$ by parallel
lookups.

If $w_1=w_2$, then $\hat{c}_1[x]=\hat{c}_2[x]$ for all $x\in\Lambda_N$,
since $w_1$ and $w_2$ are padded with $\#^M$ to the left and right.
Hence $\mu(\gamma)=\infty$. By~\eqref{point-A}, all computed pairs
$\gamma_i(x)$ have equal components. We then return
$|w_1|=\ell(S'_1)$ and $(\#,\#)$, which is the correct output for $w_1=w_2$ in Theorem~\ref{thm-main}.

If $w_1\ne w_2$, the left padding factor $\#^M$ ensures $\hat{c}_1[x]=\hat{c}_2[x]$
for all $x\in\Int{-mN/2}{0}$. Set $k=\lcp(w_1,w_2)\in\Nz$.
Since $\#\notin\Sigma$, we have $\mu(\gamma)=k$.
Moreover, $k<\max\{|w_1|,|w_2|\}\le N$ since $w_1\ne w_2$.
Hence $k\in\Int{0}{N}\subseteq\Delta_N$.
By~\eqref{point-B}, there exists $i\in[1,l]$ with $\mu_i=k$ and
$k-a_i\in\Delta_1$. Hence $k\in\Int{0}{N}\cap(a_i+\Delta_1)$,
and we have computed the pair $\gamma_i(k)$, whose components are
unequal since $\mu_i=k$.
By~\eqref{point-A}, there is no pair $\gamma_j(x)$ with unequal components and $x<k$
and if $\gamma_j(k)$ has unequal components for some $j \in [1,l]$ then $\gamma_j(k) = \pi(\gamma)$.
Thus it suffices to output the first pair $\gamma_i(x)$ in lexicographic order over $(x,i)$
with unequal components, which can be done in $\TC^0$.
\end{proof}
Hence, to prove Theorem~\ref{thm-main}, it suffices to compute in
$\TC^1$ a test list $\tests\in\Rep_1(\gamma,\Delta_N)$ for the
comparison $\gamma$ from Lemma~\ref{lem-output}.
We shall use the following sufficient condition for membership in
$\Rep_s(\gamma,A)$.

\begin{lemma}\label{lem-sufficient}
Let $s\in\Sc$, $\tests=e_1\cdots e_l\in\Et_s^*$, $\gamma:I\to\Al^2$ be a comparison on a finite interval $I\subseteq\Z$ and $A\subseteq I$.
If $I_i\subseteq I$ and $\gamma_i=\gamma\rest_{I_i}$ 
for all $i\in[1,l]$ and $A\subseteq\bigcup_{i=1}^l(a_i+\Delta_s)$, then
$\tests\in\Rep_s(\gamma,A)$.
\end{lemma}
\begin{proof}
For every $i\in[1,l]$ the equality $\gamma_{i}=\gamma\rest_{I_i}$
implies $\mu_i\ge\mu(\gamma)$. If $\mu_i=\mu(\gamma)<\infty$, then
$\pi_i=\gamma_{i}(\mu_i)=\gamma(\mu(\gamma))=\pi(\gamma)$.
This proves \eqref{point-A}.
For \eqref{point-B} suppose that $\mu(\gamma)\in A$ and choose $i\in[1,l]$
with $\mu(\gamma)\in a_i+\Delta_s\subseteq a_i+\Lambda_s=I_i$.
Since $\gamma_{i}=\gamma\rest_{I_i}$, we have $\mu_i=\mu(\gamma)$
and hence $\mu_i-a_i\in\Delta_s$.
\end{proof}

\subsection{Selecting a sublist}\label{sec-select}

Let $s\in\Sc$ and $\tests=e_1\cdots e_l\in\Et_s^*$.
A partition $\mathcal U$ of $[1,l]$ is called \emph{valid} if
$(g_i,h_i)=(g_j,h_j)$ for all $U\in\mathcal U$ and $i,j\in U$.
Unless stated otherwise, we take the coarsest valid partition.
Its parts are the nonempty sets $\{i\in[1,l]:(g_i,h_i)=(g,h)\}$
with $(g,h)\in\CG_s^2$.

Let $\mathcal U$ be valid.
For each $U\in\mathcal U$ let $i_U\in U$ be the index $i\in U$
minimizing $(a_i,i)$ lexicographically. 
We write $e_U=e_{i_U}$,
$a_U=a_{i_U}$, $b_U=b_{i_U}$, $I_U = I_{i_U}$, $\mu_U = \mu_{i_U}$ and $\delta_U=a_U-b_U\in\Delta_s$.
Note that $a_U \leq a_i$ for all $i \in U$.
For $i\in U$ define $\rho_i\in\Z$ and $q_i\in\Nz$ by
\begin{equation}
 \rho_i=\min\{a_i-\delta_U,b_i\},\qquad q_i=|a_i-\delta_U-b_i|.
 \label{eq-rho}
\end{equation}
Since $a_i-b_i,\delta_U\in\Delta_s$, both $a_i-\delta_U$
and $b_i$ belong to $a_i+\Delta_s$. Hence $\rho_i\in a_i+\Delta_s$
and $q_i\le8s$.

For every $U \in \mathcal U$ we select at most three elements from $U$:
\begin{itemize}
\item $i_U$ is selected.
\item If $q_i>0$ for some $i\in U$, we select the two
indices minimizing $(\rho_i,a_i,i)$ and $(\rho_i,-a_i,i)$,
respectively, lexicographically over all $i\in U$ with $q_i>0$.
These indices may coincide.
\end{itemize}
Let $\keep_{\mathcal U}(\tests)$ be the sublist of $\tests$ obtained
by retaining the selected positions in increasing order.

\begin{lemma}\label{lem-selection-size}
We have $|\keep_{\mathcal U}(\tests)|\le3|\mathcal U|$.
Given $\tests$ and $\mathcal U$, we can compute
$\keep_{\mathcal U}(\tests)$ in $\TC^0$.
\end{lemma}
\begin{proof}
The length bound is immediate. In $\TC^0$ we can determine the
lexicographic minima by parallel comparisons and thereby compute the
characteristic vector of the set of selected indices. Applying
Lemma~\ref{lem-sublist} to $\tests$ and this vector yields
$\keep_{\mathcal U}(\tests)$.
\end{proof}

\begin{lemma}\label{lem-shorten}
Let $s \in \Sc$, $I\subseteq\Z$ be a finite interval, $\gamma:I\to\Al^2$ a comparison and $A\subseteq I$.
If $\tests\in\Rep_s(\gamma,A)$, then
$\keep_{\mathcal U}(\tests)\in\Rep_s(\gamma,A)$.
\end{lemma}
\begin{proof}
Condition \eqref{point-A} from the definition of $\Rep_s(\gamma,A)$ is inherited
by every sublist and therefore holds also for $\keep_{\mathcal U}(\tests)$.
To verify \eqref{point-B}, assume that $x :=\mu(\gamma)\in A$.
Choose $i\in[1,l]$ as in \eqref{point-B}, i.e., $\mu_i=x$ and $|x-a_i|\le4s$.
Let $U\in\mathcal U$ be such that $i \in U$ and set
$g=g_i,h=h_i\in\CG_s$. We then have $\hat{g}[x-a_i] \neq \hat{h}[x-b_i]$.
We make the following assumption and will deduce a contradiction.

\medskip
\noindent
\emph{Assumption:} There is no selected index $j\in U$ with $\mu_j=x$
and $|x-a_j|\le4s$. 

\medskip
\noindent
For every $j\in U$ and $y\in I_j$ with
$y<x$ we have $\hat{g}[y-a_j]=\hat{h}[y-b_j]$ by \eqref{point-A}. For a selected
$j\in U$ with $|x-a_j|\le4s$ we have in addition 
$\hat{g}[x-a_j]=\hat{h}[x-b_j]$. Otherwise $\mu_j=x$ by \eqref{point-A}, contradicting our assumption.
The following claim will be applied repeatedly:

\medskip
\noindent
\emph{Claim:} Let $k\in U$, $v\in[-16s,8s]$ and $y=\rho_k+v$.
 If $y<x$ or ($y=x$ and $|x-a_k|\le4s$), then
 $y \in I_k$ and
\begin{equation}
 \hat{g}[y-a_k]=\hat{h}[y-b_k]\quad\Longleftrightarrow\quad \hat{h}[v]=\hat{h}[v-q_k].
 \label{eq-local}
\end{equation}
\emph{Proof of the claim:}
For this, assume that $y<x$ or ($y=x$ and $|x-a_k|\le4s$) and compare the test $e_k$ at $y$ with the test $e_U$ at
$y'=a_U+y-a_k\le y$. Since $|\rho_k-a_k|\le4s$, we have
$|y'-a_U|=|y-a_k| = |\rho_k+v-a_k| \le20s\le ms/2$. Thus $y\in I_k$ and $y'\in I_U$.
If $y'<x$, then $\hat{g}[y'-a_U]=\hat{h}[y'-b_U]$ by \eqref{point-A}.
If $y'=x$, then $y'=y=x$ and $a_U=a_k$, whence $|x-a_U|\le4s$.
Since $i_U$ is selected, our assumption implies $\hat{g}[y'-a_U]=\hat{h}[y'-b_U]$.
Consequently $\hat{g}[y-a_k]=\hat{g}[y'-a_U]=\hat{h}[y'-b_U]=
\hat{h}[y-a_k+\delta_U]$. With the following set equality this implies~\eqref{eq-local} and hence shows the claim.
\[
 \{y-b_k,y-a_k+\delta_U\}
 =\{y-\min\{a_k-\delta_U,b_k\},y-\max\{a_k-\delta_U,b_k\}\}
 \stackrel{\text{\eqref{eq-rho}}}{=}\{v,v-q_k\}.
\]
The left part of Figure~\ref{fig-shorten} illustrates the case $b_k<a_k-\delta_U$.

\begin{figure}[t]
\centering
\begin{tikzpicture}[x=1mm,y=1mm,font=\small,
    measure/.style={line width=.5pt,>={Stealth[length=1.8mm]}},
    letter/.style={draw=context,fill=context!10,minimum width=24mm,
                   minimum height=7mm,inner sep=.6mm},
    relation/.style={fill=white,inner sep=.6mm,font=\normalsize\boldmath}]
  \definecolor{context}{RGB}{26,83,115}
  \definecolor{offset}{RGB}{163,53,22}
  \foreach \y/\word in {26/g,0/h} {
    \begin{scope}[yshift=\y mm]
      \node[left=1.5mm] at (0,3) {$\hat{\word}$};
      \fill[black!4] (0,0) rectangle (64,6);
      \foreach \p in {4,12,20,28,36,44,52,60}
        \draw[black!60] (\p,0) -- (\p,6);
      \foreach \p in {8,56} \node at (\p,3) {$\cdots$};
      \draw (0,0) rectangle (64,6);
    \end{scope}
  }
  \foreach \p/\y in {32/26,16/0,48/0} {
    \draw[context,fill=context!15,thick] (\p-4,\y) rectangle (\p+4,\y+6);
    \fill[context] (\p,\y+3) circle[radius=.85mm];
  }
  \node[above=1mm] at (32,32) {$y-a_k=y'-a_U$};
  \draw[measure,context,->] (32,26) -- (16,6)
    node[midway,left=1.1mm] {$\gamma_{e_U}(y')$};
  \draw[measure,->] (32,26) -- (48,6)
    node[midway,right=1.1mm] {$\gamma_k(y)$};
  \draw[black!60] (16,0) -- (16,-3.3) (48,0) -- (48,-3.3);
  \draw[measure,<->] (16,-3) -- (48,-3)
    node[midway,fill=white,inner sep=.8mm] {$q_k$};
  \node[below=.4mm] at (16,-3) {$y'-b_U=v-q_k$};
  \node[below=.4mm] at (48,-3) {$y-b_k=v$};
  \node[letter] (z)  at (86,29) {$\hat{h}[z]$};
  \node[letter] (zj) at (126,29) {$\hat{h}[z-q_j]$};
  \node[letter] (zi) at (86,1) {$\hat{h}[z-q_i]$};
  \node[letter] (zij) at (126,1) {$\hat{h}[z-q_i-q_j]$};
  \draw[context,thick] (z) -- (zj) node[midway,relation] {$=$}
    node[midway,above=2mm] {$(j,z)$};
  \draw[context,thick] (zj) -- (zij) node[midway,relation] {$=$}
    node[midway,left=2mm] {$(i,z-q_j)$};
  \draw[context,thick] (zi) -- (zij) node[midway,relation] {$=$}
    node[midway,below=2mm] {$(j,z-q_i)$};
  \draw[offset,thick] (z) -- (zi) node[midway,relation] {$\ne$}
    node[midway,right=2mm] {\eqref{eq-fail}};
\end{tikzpicture}
\caption{The proof of Lemma~\ref{lem-shorten}. On the left, $b_k<a_k-\delta_U$.
The tests $e_U$ at $y'$ and
$e_k$ at $y$ compare the same letter of $\hat{g}$ with two letters
of $\hat{h}$ at distance $q_k$. On the right, each blue equality is labelled
by the choice of $(k,v)$ in~\eqref{eq-local} that yields it. The
three equalities contradict~\eqref{eq-fail}.}
\label{fig-shorten}
\end{figure}
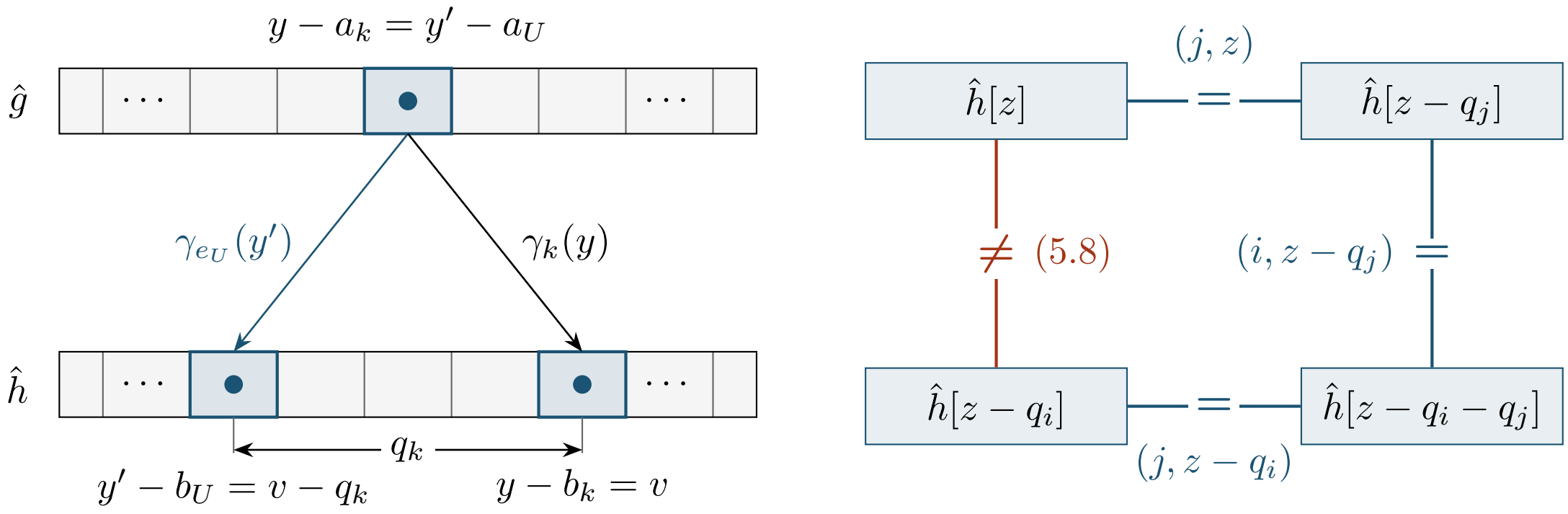

Since $x,\rho_i\in a_i+\Delta_s$, we have
$z:=x-\rho_i\in[-8s,8s]$. Applying the claim with $k=i$, $y=x$
and $v=z$ gives
\begin{equation}
 \hat{h}[z]\ne \hat{h}[z-q_i].
 \label{eq-fail}
\end{equation}
In particular $q_i>0$. Among the indices $k\in U$ with $q_k>0$
we selected two indices minimizing $\rho_k$. If $\min\{ \rho_k : k \in U, q_k>0\} < \rho_i$, let $j\in U$ be either of the two selected indices, so that $\rho_j<\rho_i$ and $q_j>0$.
Otherwise $\min\{ \rho_k : k \in U, q_k>0\} = \rho_i$. All intervals $a_k+\Delta_s$
with $q_k>0$ and $\rho_k=\rho_i$ contain $\rho_k$ and hence $\rho_i$. Thus the two
intervals $a_k+\Delta_s$ with smallest and largest $a_k$ cover their union,
which contains $x$ since $x\in a_i+\Delta_s$. By the selection
rule we can therefore choose a selected index $j\in U$ with
$q_j>0$, $\rho_j=\rho_i$ and $|x-a_j|\le4s$.
In both cases we have $\rho_j \le \rho_i$ and $q_j>0$.
We now apply the above claim three times. The right part of
Figure~\ref{fig-shorten} shows the resulting equalities.
\begin{itemize}
\item For $k=j$ and $v=z\in[-8s,8s]$ we have $y=\rho_j+z\le\rho_i+z=x$.
If $y<x$, then $\hat{g}[y-a_j]=\hat{h}[y-b_j]$ by \eqref{point-A}. If $y=x$, then
$\rho_j=\rho_i$ and $|x-a_j|\le4s$ by the choice of $j$.
Since $j$ is selected, we get again $\hat{g}[y-a_j]=\hat{h}[y-b_j]$ by our assumption. Hence
$\hat{h}[z]=\hat{h}[z-q_j]$ by \eqref{eq-local}.
\item For $k=i$ and $v=z-q_j\in[-16s,8s]$ we have
$y=\rho_i+v = \rho_i + z-q_j = x-q_j<x$. Thus \eqref{point-A} and~\eqref{eq-local} give
$\hat{h}[z-q_j]=\hat{h}[z-q_j-q_i]$.
\item For $k=j$ and $v=z-q_i\in[-16s,8s]$ we have
$y=\rho_j+z-q_i\le \rho_i+z-q_i = x-q_i<x$. Thus \eqref{point-A} and~\eqref{eq-local} give
$\hat{h}[z-q_i]=\hat{h}[z-q_i-q_j]$.
\end{itemize}
It follows that $\hat{h}[z]=\hat{h}[z-q_j]=\hat{h}[z-q_j-q_i]=\hat{h}[z-q_i]$,
contradicting~\eqref{eq-fail}.
\end{proof}

\subsection{Translating and composing test lists}\label{sec-translate}

Let $s,t\in\Sc$ with $s<t$. For $a\in\Z$ and $f\in\Et_s$ define
the \emph{translation} of $f$ by $a$ as
\begin{equation}
 a+f=(g_f,h_f,a+a_f,a+b_f)\in\Et_s.
 \label{eq-translate-test}
\end{equation}
For $\tests=f_1\cdots f_l\in\Et_s^*$ set
$a+\tests=(a+f_1)\cdots(a+f_l)\in\Et_s^*$.
Recall the intervals $\Delta_s$ and $\Delta_t$ from~\eqref{eq:IsDeltas}.
By~\eqref{eq-translate-test}, $I_{a+f}=a+a_f+\Lambda_s=a+I_f$. Moreover,
\[ \gamma_{a+f}(a+y) \stackrel{\text{\eqref{eq-test}}}{=}
(\hat{g}_f[y-a_f],\hat{h}_f[y-b_f])=\gamma_f(y)
\]
for every $y\in I_f$. Hence $\mu_{a+f}=a+\mu_f$ and if $\mu_f<\infty$, then
$\pi_{a+f}=\pi_f$.

For $e\in\Et_t$ we have $I_e=a_e+\Lambda_t$ and
$\gamma_e(y+a_e)=\gamma_t[g_e,h_e,a_e-b_e](y)$ for every $y\in \Lambda_t$ by \eqref{eq:gamma_e-gamma_s}.
Consequently, for $\tests\in\Et_s^*$,
\begin{equation}
 \tests\in\Rep_s(\gamma_t[g_e,h_e,a_e-b_e],\Delta_t)
 \quad\Longleftrightarrow\quad
 a_e+\tests\in\Rep_s(\gamma_e,a_e+\Delta_t).
 \label{eq-translate}
\end{equation}
Indeed, translating all intervals and mismatch positions by $a_e$
preserves the inclusions and inequalities in \eqref{point-A} as well as the
ordered pairs at the first mismatch. In \eqref{point-B}, the interval $\Delta_t$
is translated by $a_e$ and the differences $\mu_f-a_f$ are unchanged.

\begin{lemma}\label{lem-product}
Let $\gamma:I\to\Al^2$ be a comparison and $A\subseteq I$.
If $\tests=e_1e_2\cdots e_l\in\Rep_t(\gamma,A)$
and $\tests_i\in\Rep_s(\gamma_{e_i},a_{e_i}+\Delta_t)$ for every $i\in[1,l]$,
then $\tests_1\tests_2\cdots\tests_l\in\Rep_s(\gamma,A)$.
\end{lemma}

\begin{proof} 
Write $\tests_i=f_{i,1}\cdots f_{i,l_i}$. 
Let $i\in[1,l]$ and $j\in[1,l_i]$.
By \eqref{point-A} for $\tests_i$ and $\tests$ we have $I_{f_{i,j}}\subseteq I_{e_i}$
and $I_{e_i}\subseteq I$, respectively. Moreover, \eqref{point-A} for $\tests_i$ and $\tests$ gives
\begin{equation}
 \mu_{f_{i,j}}\ge\mu_{e_i}\ge\mu(\gamma).
 \label{eq-chain}
\end{equation}
If $\mu_{f_{i,j}}=\mu(\gamma)<\infty$, then both inequalities
in~\eqref{eq-chain} are equalities. Thus by \eqref{point-A} for $\tests_i$ and $\tests$
we have $\pi_{f_{i,j}}=\pi_{e_i}=\pi(\gamma)$.
This proves \eqref{point-A} for the test list $\tests_1\tests_2\cdots\tests_l$.

For \eqref{point-B} assume that $x:=\mu(\gamma)\in A$. By \eqref{point-B} for $\tests$
there exists $i\in[1,l]$ with $\mu_{e_i}=x$ and $x-a_{e_i}\in\Delta_t$.
Thus $\mu(\gamma_{e_i})=\mu_{e_i}=x\in a_{e_i}+\Delta_t$.
By \eqref{point-B} for $\tests_i$ there exists $j\in[1,l_i]$ such that
$\mu_{f_{i,j}}=x$ and $x-a_{f_{i,j}}\in\Delta_s$.
This proves \eqref{point-B} for $\tests_1\tests_2\cdots\tests_l$.
\end{proof}

\subsection{Parameterized tests}\label{sec-param}

In this section we introduce parameterized test lists. Using them we can represent a large number of test lists
by a single parameterized test list. For $s\in\Sc$ we define the set $\pEt_s$ of \emph{parameterized tests} at scale $s$ as
\[
\pEt_s=\CG_s^2\times\Z^2\times\{0,-1\}^2.
\]
For $e=(g,h,a,b,\alpha,\beta)\in\pEt_s$ we write
$g_e=g$, $h_e=h$, $\alpha_e=\alpha$ and $\beta_e=\beta$.
For $d\in\Z$ set
$a_e(d)=a+\alpha_e d$, $b_e(d)=b+\beta_e d$ and
$\delta_e(d)=a_e(d)-b_e(d)$. The \emph{evaluation} of $e$ at $d$ is
$e(d)=(g_e,h_e,a_e(d),b_e(d))$.
Thus $e(d)\in\Et_s$ if and only if $\delta_e(d)\in\Delta_s$.
We do not require $e(0)\in\Et_s$.

For $\tests=e_1\cdots e_l\in\pEt_s^*$ and $i\in[1,l]$
we write $e_i=(g_i,h_i,a_i,b_i,\alpha_i,\beta_i)$ and,
for $d\in\Z$, $a_i(d)=a_i+\alpha_i d$, $b_i(d)=b_i+\beta_i d$ and
$\tests(d)=e_1(d)\cdots e_l(d)$.

The following lemma shows how to shorten parameterized test lists.
\begin{lemma}\label{lem-param}
Given $\tests\in\pEt_s^*$ and $d_0\in\Z$
with $\tests(d_0)\in\Et_s^*$, one can compute in $\TC^0$ a
sublist $\tests'$ of $\tests$ with the following properties:
\begin{itemize}
\item $|\tests'|\le 12|\CG_s|^2$ and
\item for all comparisons $\gamma$ on a finite interval
$I\subseteq\Z$, all $d\in\Z$ and all $A\subseteq I$,
$\tests(d)\in\Rep_s(\gamma,A)$ implies $\tests'(d)\in\Rep_s(\gamma,A)$.
\end{itemize}
\end{lemma}

\begin{proof}
Let $\tests=e_1\cdots e_l\in\pEt_s^*$ and
$\mathcal U$ be the partition of $[1,l]$
by equality of the tuples $(g_i,h_i,\alpha_i,\beta_i)$.
For every $d\in\Z$ with $\tests(d)\in\Et_s^*$ this partition is
valid for $\tests(d)$.
To obtain $\tests'$, we retain in $\tests$ the positions selected for
$\keep_{\mathcal U}(\tests(d_0))$.
Lemma~\ref{lem-selection-size} gives $|\tests'|\le3|\mathcal U|\le12|\CG_s|^2$
and the claimed $\TC^0$-computation.

Let $d\in\Z$ with $\tests(d)\in\Et_s^*$ and $U\in\mathcal U$.
For all $i,j\in U$ the differences $a_i(d)-a_j(d)$ and
$b_i(d)-b_j(d)$ are independent of $d$ since
$\alpha_i=\alpha_j$ and $\beta_i=\beta_j$.
Hence the index $i_U$ minimizing $(a_i(d),i)$ lexicographically
over $i\in U$ is independent of $d$.
Set $a_U(d)=a_{i_U}(d)$, $b_U(d)=b_{i_U}(d)$ and
$\delta_U(d)=a_U(d)-b_U(d)\in\Delta_s$.
For $i\in U$ let $\rho_i(d),q_i(d)$ be the values
in~\eqref{eq-rho} for $\tests(d)$. Then
\begin{align*}
 \rho_i(d)-b_U(d)&=\min\{a_i(d)-a_U(d),b_i(d)-b_U(d)\},\\
 q_i(d)&=|(a_i(d)-a_U(d))-(b_i(d)-b_U(d))|.
\end{align*}
Both right-hand sides are independent of $d$. Thus neither the
set of indices with $q_i(d)>0$ nor the two lexicographic orders
on this set depend on $d$.
Hence $\tests'(d)=\keep_{\mathcal U}(\tests(d))$ and
Lemma~\ref{lem-shorten} applies.
\end{proof}

\section{Comparison tables and their composition}\label{sec-compose}

Recall that by Lemma~\ref{lem-output} we need a test list
$\tests \in \Rep_1(\gamma,\Delta_N)$ for $\gamma=\gamma_N[c_1,c_2,0]$, where the shift between $c_1$ and $c_2$
is zero. But during composition we need other shifts. To see this
take scales $s,u\in\Sc$ with $s<u$. To replace a test $e=(g,h,a,b)\in\Et_u$
by a list of tests at scale $s$ as in Lemma~\ref{lem-product}, we need a list in
$\Rep_s(\gamma_e,a+\Delta_u)$. By~\eqref{eq-translate} we can take
$a+\tests$ for any $\tests\in\Rep_s(\gamma_u[g,h,a-b],\Delta_u)$.
Even for fixed contexts $g,h\in\CG_u$ the difference $a-b$ can be
any shift $d\in\Delta_u$. We therefore use a table to specify a list
in $\Rep_s(\gamma_u[g,h,d],\Delta_u)$ for every such $d$.
Since $|\Delta_u|=8u+1$ can be exponential in $n$, we cannot afford
to store a separate list for every shift. 
In Lemma 6.3 we show how to compute in $\mathsf{TC}^0$ a single list of parameterized tests for all shifts in a given sufficiently short interval 
$I\subseteq\Delta_u$. For this we compose tables using an intermediate scale $t\in\Sc$
with $s<t<u$.

\subsection{Tables and keys}\label{sec-grid}

Fix $s,u\in\Sc$ with $s<u$ and $g,h\in\CG_u$. 
We construct tables $\Tabs_{s,u}[g,h]$ (called the \emph{tables for $(s,u)$}) in rounds $p\in[0,\log n]$. 
Define 
\begin{equation} \label{def:psu}
p_{s,u}=\min\{i\in[0,\log n]:\log(u/s) \le 2^{i+1}\log m\}.
\end{equation}
Then the table
$\Tabs_{s,u}[g,h]$ is constructed in round $p_{s,u}$
(see lines~\ref{line-rounds}--\ref{line-large} of Algorithm~\ref{alg} in Section~\ref{sec-alg}).
In particular, round $0$ deals with all ratios $u/s\le m^2$.
Define
\begin{equation} \label{def:tau-sigma}
\sigma_{s,u} =\lfloor s/2^{p_{s,u}}\rfloor\in\Nz, \qquad \tau_{s,u} =\lceil s/2^{p_{s,u}}\rceil\in\N. 
\end{equation}
Note that $\tau_{s,u}$ is a power of two bounded by $s$. Moreover, $\tau_{s,u} = \max\{\sigma_{s,u},1\}$.
Define
\begin{equation}
 K_{s,u}=\Delta_u\cap \tau_{s,u} \cdot \Z,\qquad
 \Delta_{s,u}(d_0)=\Delta_u\cap[d_0-\sigma_{s,u},d_0+\sigma_{s,u}]\quad(d_0\in K_{s,u}).
 \label{eq-grid}
\end{equation}
A \emph{table} $\Tabs_{s,u}[g,h]$ assigns to every
\emph{key} $d_0\in K_{s,u}$ a list
$\Tabs_{s,u}[g,h,d_0]\in\pEt_s^*$ of parameterized tests.
For its evaluation as defined in Section~\ref{sec-param} we require
\begin{equation}
 \Tabs_{s,u}[g,h,d_0](d)
 \in\Rep_s(\gamma_u[g,h,d],\Delta_u)
 \quad\text{for all } d\in \Delta_{s,u}(d_0).
 \label{eq-table}
\end{equation}
Thus the first index of $\Tabs_{s,u}[g,h]$ is the scale of the
tests and the second is the scale of the contexts $g$ and $h$.
We store lists individually for polynomially many keys and, if any
keys remain, one common list for them. Thus we can look up a list
even if $|K_{s,u}|$ is exponential.

\begin{lemma}\label{lem-test-bits}
Let $s,u\in\Sc$ with $s<u$, $g,h\in\CG_u$ and $d_0\in K_{s,u}$.
Every parameterized test occurring in $\Tabs_{s,u}[g,h,d_0]$ can be
represented by $\bigO(n)$ bits.
\end{lemma}

\begin{proof}
Fix a parameterized test $e=(g_e,h_e,a_e,b_e,\alpha_e,\beta_e)\in\pEt_s$
occurring in $\Tabs_{s,u}[g,h,d_0]$.
By Lemma~\ref{lem-front}(b), we can store $g_e,h_e\in\CG_s$ as indices
in $\CG_s$ using $\bigO(\log|\CG_s|)=\bigO(\log n)$ bits.
The coefficients $\alpha_e,\beta_e\in\{0,-1\}$ require one bit each.
Since $d_0\in\Delta_{s,u}(d_0)$ by~\eqref{eq-grid}, we obtain
$e(d_0)\in\Et_s$ and $I_{e(d_0)}\subseteq\Lambda_u$
by~\eqref{eq-table} and~\eqref{point-A}.
Since $b_e(d_0)-a_e(d_0)\in\Delta_s\subseteq\Lambda_s$, we have
$\{a_e(d_0),b_e(d_0)\}\subseteq a_e(d_0)+\Lambda_s=I_{e(d_0)}\subseteq\Lambda_u$.
As $|d_0|\le 4u$ and $u \leq N$, we obtain $\max\{|a_e|,|b_e|\}\le mu/2+|d_0|\le(m/2+4)N$.
By~\eqref{eq-const}, $m=2^{10}n$ and $N=2^{n/8}$, so $\bigO(n)$ bits suffice to represent $e$.
\end{proof}

\begin{lemma}\label{lem-key}
Let $s,u\in\Sc$ with $s<u$ and let $I=[a,b]\subseteq\Delta_u$
be a nonempty interval with $b-a\le\sigma_{s,u}$.
Given $s,u$ and $b$ in binary, we can compute in $\TC^0$
a key $d_0\in K_{s,u}$ with $I\subseteq\Delta_{s,u}(d_0)$.
\end{lemma}

\begin{proof}
Since $\tau_{s,u}$ and $u$ are powers of two and $\tau_{s,u}\le s<u$,
$\tau_{s,u}$ divides $u$. Hence $-4u\in K_{s,u}$ and we can set
$d_0=\lfloor b\rfloor_{K_{s,u}}\in K_{s,u}$.
By~\eqref{eq-grid} we have $0\le b-d_0\le\tau_{s,u}-1\le\sigma_{s,u}$.
Since $b-a\le\sigma_{s,u}$, we get
$d_0-\sigma_{s,u}\le b-\sigma_{s,u}\le a \le b \le d_0+\sigma_{s,u}$.
Since $I\subseteq\Delta_u$, we obtain $I\subseteq\Delta_{s,u}(d_0)$.
Since $n,s,u$ are powers of two, we can test the inequalities defining
$p_{s,u}$ in parallel and compute $p_{s,u}$ and $\tau_{s,u}$ in $\TC^0$.
We obtain $d_0$ by rounding $b$ down to a multiple of
$\tau_{s,u}$, again in $\TC^0$.
\end{proof}

\subsection{A composition lemma for tables}\label{sec-one}

\begin{lemma}\label{lem-compose}
Let $s,t,u\in\Sc$ with $s<t<u$ and $g,h\in\CG_u$. Given
\begin{itemize}
\item the table $\Tabs_{t,u}[g,h]$,
\item all tables $\Tabs_{s,t}[g',h']$ for all $g',h'\in\CG_t$, and
\item binary encoded $a,b\in\Z$ with $a\le b$,
$I:=[a,b]\subseteq\Delta_u$ and $b-a\le\min\{\sigma_{s,t},\sigma_{t,u}\}$,
\end{itemize}
we can compute in $\TC^0$ a list
$\tests\in\pEt_s^*$ with $|\tests|\le12|\CG_s|^2=\bigO(n^6)$
such that for all $d\in I$
\begin{equation}
 \tests(d)\in\Rep_s(\gamma_u[g,h,d],\Delta_u).
 \label{eq-interval}
\end{equation}
\end{lemma}

\begin{proof}
We have $b-a\le\sigma_{t,u}$.
By Lemma~\ref{lem-key} we can compute in $\TC^0$ a key $d'_0\in K_{t,u}$
with $I\subseteq\Delta_{t,u}(d'_0)$. Let
\[ \tests_t=\Tabs_{t,u}[g,h,d'_0]\in\pEt_t^*.\]
For each $d\in I$ we have
\[ \tests_t(d)\in\Rep_t(\gamma_u[g,h,d],\Delta_u)\] by~\eqref{eq-table}.
We write $\tests_t=e_1\cdots e_k$ with $e_i = (g_i,h_i,a_i,b_i,\alpha_i,\beta_i)$ and $\delta_i(d) = a_i(d)-b_i(d)= a_i - b_i + (\alpha_i-\beta_i) d$
according to the notation from Section~\ref{sec-param}.

For each $i\in[1,k]$ let $D_i=\{\delta_{i}(d):d\in I\}$.
Since $e_i(d)\in\Et_t$ for all $d\in I$, we have $D_i\subseteq\Delta_t$.
Moreover, since $\alpha_i-\beta_i\in\{-1,0,1\}$, $D_i$ is an interval and
\[ \max D_i-\min D_i=|\delta_{i}(b)-\delta_{i}(a)|\le b-a\le\sigma_{s,t}.\]
By Lemma~\ref{lem-key} we can compute in parallel for all $i \in [1,k]$ in $\TC^0$ a key $d'_i\in K_{s,t}$
with $D_i\subseteq\Delta_{s,t}(d'_i)$. Let
\[ \tests_{s,i}=\Tabs_{s,t}[g_i,h_i,d'_i]\in\pEt_s^*.\]
For each $d\in I$ we have
\[\tests_{s,i}(\delta_{i}(d))\in\Rep_s(\gamma_t[g_i,h_i,\delta_{i}(d)],\Delta_t)\]
by~\eqref{eq-table}.
We write $\tests_{s,i}=f_{i,1}\cdots f_{i,l_i}$.
For each $d\in I$ and $i\in[1,k]$ we obtain
\[ a_i(d)+\tests_{s,i}(\delta_{i}(d))\in\Rep_s(\gamma_{e_i(d)},a_i(d)+\Delta_t)\]
by applying~\eqref{eq-translate} to $e_i(d)$.
By Lemma~\ref{lem-product} applied to $\tests_t(d)\in\Rep_t(\gamma_u[g,h,d],\Delta_u)$ we obtain
\[ (a_1(d)+\tests_{s,1}(\delta_{1}(d))) \, (a_2(d)+\tests_{s,2}(\delta_{2}(d))) \cdots (a_k(d)+\tests_{s,k}(\delta_{k}(d))) \in \Rep_s(\gamma_u[g,h,d],\Delta_u).
\]
We claim that this list is $\tests'(d)$ for a single
list $\tests'\in\pEt_s^*$ independent of $d$.
Let $i\in[1,k]$, $j\in[1,l_i]$ and
$f=f_{i,j}=(g_f,h_f,a_f,b_f,\alpha_f,\beta_f)\in\pEt_s$.
By~\eqref{eq-translate-test}, the test $a_i(d)+f(\delta_i(d))$
has contexts $g_f,h_f$ and origins
\[
\begin{aligned}
 a_i(d)+a_f(\delta_i(d))
 &=a_i(d)+a_f+\alpha_f\delta_i(d) =\begin{cases}
 a_i+a_f+\alpha_i d & \text{if }\alpha_f=0,\\
 b_i+a_f+\beta_i d & \text{if }\alpha_f=-1,
 \end{cases}\\[1ex]
 a_i(d)+b_f(\delta_i(d))
 &=a_i(d)+b_f+\beta_f\delta_i(d)=\begin{cases}
 a_i+b_f+\alpha_i d & \text{if }\beta_f=0,\\
 b_i+b_f+\beta_i d & \text{if }\beta_f=-1.
 \end{cases}
\end{aligned}
\]
Thus the coefficient of $d$ in each origin belongs to
$\{\alpha_i,\beta_i\}\subseteq\{0,-1\}$.
Hence, there exists a single parameterized test in $\pEt_s$
that, when evaluated at $d$, yields
$a_i(d)+f(\delta_i(d))$ for all $d\in I$.
Listing these parameterized tests
in lexicographic order of $(i,j)$ gives $\tests'$.

Since $k$ and each $l_i$ are bounded by the input length,
$|\tests'|=l_1+\cdots+ l_k$ is bounded by the square of the input length.
The test for $(i,j)$ has position $l_1 + \cdots + l_{i-1}+ j$ in $\tests'$.
Hence we can construct $\tests'$ in $\TC^0$.

Since $a\in I$, we have $\tests'(a)\in\Et_s^*$.
Applying Lemma~\ref{lem-param} to $\tests'$ and $a$ allows us to compute in $\TC^0$
a sublist $\tests\in\pEt_s^*$ of $\tests'$ satisfying~\eqref{eq-interval}
with $|\tests|\le12|\CG_s|^2$. Since $|\CG_s|=\bigO(n^3)$ by
Lemma~\ref{lem-front}(b), we have $|\tests|=\bigO(n^6)$.
\end{proof}

\section{Constructing the tables for scales with a small ratio}\label{sec-small}

Recall that $p_{s,u}=0$ for scales $s<u$ is equivalent to $u/s\le m^2$.
In this case there are only polynomially many keys in $K_{s,u}$, so we can compute
a separate list for each key in parallel. 

\begin{lemma}\label{lem-small}
Given scales $s<u$ with $p_{s,u}=0$ in binary, contexts $g,h\in\CG_u$ and their $s$-frontiers,
one can compute in $\TC^0$ a table $\Tabs_{s,u}[g,h]$
satisfying~\eqref{eq-table}. We have $|K_{s,u}|=8u/s+1=\bigO(n^2)$
and $|\Tabs_{s,u}[g,h,d_0]|=\bigO(n^4)$ for every $d_0\in K_{s,u}$.
\end{lemma}

\begin{proof}
We have
$\sigma_{s,u}=\tau_{s,u}=s$ and $K_{s,u} = \Delta_u \cap s \Z$ by~\eqref{eq-grid}.
Thus, there are $|K_{s,u}| = 8u/s+1 = \mathcal{O}(n^2)$ keys and they can be constructed in $\TC^0$.
For every key $d_0\in K_{s,u}$ we now compute the list $\Tabs_{s,u}[g,h,d_0]$ in $\TC^0$.
We use the sets $\partial_s g$ and $\partial_s h$ from \eqref{eq:partial}.

Fix $d_0\in K_{s,u}$. Let $a_1<\cdots<a_l$ be the elements of
$\partial_s g\cap[-4u-s,4u+s]$. For $i\in[1,l]$ we have
$|a_i+d_0|\le 8u+s\le mu/4$ since $|a_i|\le 4u+s$, $|d_0|\le 4u$,
$s<u$ and $m\ge 36$. Hence, by~\eqref{eq-beta},
$b_i=\lfloor a_i+d_0\rfloor_{\partial_s h}\in\partial_s h$
is well defined and satisfies $0\le a_i+d_0-b_i<s$.
Set 
\[ e_i=(g_{s,a_i},h_{s,b_i},a_i,b_i,0,-1)\in\pEt_s.
\]
For $d\in \Delta_{s,u}(d_0)$ we have $|d-d_0| \le s$ by \eqref{eq-grid} and hence
$|a_i-b_i+d|\le2s$. Thus,
$e_i(d)=(g_{s,a_i},h_{s,b_i},a_i,b_i-d)\in\Et_s$.
Since $|a_i|+ms/2\le4u+s+ms/2\le mu/2$, we have
$I_{e_i(d)}\subseteq \Lambda_u$. Moreover, for every $x\in I_{e_i(d)}$ we have
\[
 \gamma_{e_i(d)}(x) \stackrel{\text{\eqref{eq-test}}}{=}
 (\hat{g}_{s,a_i}[x-a_i],\hat{h}_{s,b_i}[x-b_i+d])
 \stackrel{\text{\eqref{eq:g_sa}}}{=} (\hat{g}[x],\hat{h}[x+d]) \stackrel{\text{\eqref{eq:gamma_s}}}{=} \gamma_u[g,h,d](x),
\]
and hence $\gamma_{e_i(d)}=\gamma_u[g,h,d]\rest_{I_{e_i(d)}}$.
Set $\Tabs_{s,u}[g,h,d_0]=e_1\cdots e_l \in\pEt_s^*$. For $x\in\Delta_u$ let
$a=\lfloor x\rfloor_{\partial_s g}$. Then $|a|\le4u+s$ and
$0\le x-a<s$ by~\eqref{eq-beta}. Hence $a=a_i$ for some $i\in[1,l]$
and $x\in a_i+\Delta_s$.
Lemma~\ref{lem-sufficient} now gives
$\Tabs_{s,u}[g,h,d_0](d)\in\Rep_s(\gamma_u[g,h,d],\Delta_u)$.

For $g=(v,w)\in\CG_u$ we have $\ell(vw)<2(m+1)u$.
By Lemma~\ref{lem-front}(a),
every interval of size $s$ in $\hat{g}$ meets at most $2n+1$ of the $s$-blocks of $g$.
Hence $|\front_s(vw)|\le 2(m+1)(u/s)(2n+1)=\bigO(n^4)$ and 
 $|\Tabs_{s,u}[g,h,d_0]| = l \leq |\partial_s g| \leq |\front_s(vw)|=\bigO(n^4)$.
Since $u/s\le m^2$, we can precompute the $s$-frontiers of $g$ and $h$
in $\TC^1$ by Lemma~\ref{lem-front}(c).
Using these $s$-frontiers we can compute the sets
$\partial_s g$ and $\partial_s h$ and hence all $e_i$ for $i\in[1,l]$
in $\TC^0$ by prefix sums, comparisons and parallel lookups.
\end{proof}

\section{Constructing the tables for scales with a large ratio}\label{sec-many}

Throughout this section we consider fixed scales $s,u\in\Sc$ with $s<u$ in binary notation and 
contexts $g,h\in\CG_u$. They are implicit inputs to all algorithms and circuits in this section.
For $u/s>m^2$ we construct $\Tabs_{s,u}[g,h]$ from tables computed in
earlier rounds. The number of keys may now be exponential in $n$.
We then choose two suitably placed occurrences of a sufficiently long
factor in $\hat{g}$ (see Lemma~\ref{lem-distance}). Let $B\in\N$
be the distance between their starting positions. We then compare
letters at distance $B$ in each of $\hat{g}$ and $\hat{h}$, which yields
two test lists $L'$ and $L''$ (Lemma~\ref{lem-self}).
The test lists $L'$ and $L''$ yield a common
list of parameterized tests for all but polynomially many keys (Lemmas~\ref{lem-common-size} and~\ref{lem-common}).
For the remaining keys we apply Lemma~\ref{lem-compose} in parallel.

Let $\ell=\log(u/s)>2\log m$.
Set $\ell_1=\lceil\ell/2\rceil$, $\ell_2=\lfloor\ell/2\rfloor$,
$t=u/2^{\ell_1}\in\Sc$ and $u'=u/m\in\Sc$. Since $\ell$ and $\log m$ are integers, we have
$\ell \geq 2 \log m +1$ and hence  
$\ell_1\ge\log m+1$, $\ell_2\ge\log m$.
Thus $0<\log m<\ell_1<\ell$ and therefore
\[ s=\frac{u}{2^\ell}
<\frac{u}{2^{\ell_1}}=t
<\frac{u}{m}=u'<u.\]
We use the tables for $(t,u)$, $(t,u')$ and $(s,t)$.
We have $\log(u/t)=\ell_1$, $\log(u'/t)=\ell_1-\log m$ and
$\log(t/s)=\ell_2$.
By the definition of $p_{s,u}$ in \eqref{def:psu} we have $p_{s,u}\ge1$ and
$\ell\le2^{p_{s,u}+1}\log m$. Since $\log m\in\N$, we obtain
$\ell_2\le\ell_1\le2^{p_{s,u}}\log m$. Hence
\begin{equation} \label{eq:smaller-tables-available}
\max\{p_{t,u},p_{t,u'},p_{s,t}\}<p_{s,u}
\end{equation}
and all three families of tables are available before round $p_{s,u}$.
Figure~\ref{fig-table} in the appendix summarizes the construction of $\Tabs_{s,u}[g,h]$.

\subsection{Two comparisons at a fixed distance}

\begin{lemma}\label{lem-distance}
We can compute in $\TC^0$ the binary representations of $Z,B\in\N$ such that
\begin{align}
 Z&\ge mu/8,\qquad Z+9u+B\le mu/4,
 \label{eq-place}\\
 \hat{g}[y]&=\hat{g}[y-B]\quad\text{for all }y\in\Int{-Z-9u}{-Z}.
 \label{eq-equal}
\end{align}
\end{lemma}

\begin{proof}
Fix $j\in\{1,2\}$ and $x\in\Gamma^*$ such that $xvw$ is a prefix of
$\front_u(S_j)$. By~\eqref{eq:gap-i}, position $i\in\Int{-\ell(v)}{\ell(w)}$
of $\hat{g}$ corresponds to position $\ell(xv)+i$ of $\rho^*(S_j)$.

Since $\ell(v)\ge mu$ and $9(4n+2)\le m/8$, we can apply
Lemma~\ref{lem-repeat} with $k=9u$ to the interval $I$ in $\rho^*(S_j)$
corresponding to the first $9(4n+2)u$ positions of $\Int{-mu/4}{-mu/8}$ in $\hat{g}$.
Since $u\le k$, the two cuts from the lemma are of the form
$\ell(xv)+b_1$ and $\ell(xv)+b_2$, where $b_1,b_2\in\Int{-mu/4}{-mu/8}$
are block boundaries of $g$ with $b_2-b_1\ge9u$.
Moreover, there exists $a\in\{-9u,0\}$ such that
\[A_i:=\Int{b_i+a}{b_i+a+9u}\subseteq\Int{-mu/4}{-mu/8}\]
 for $i\in\{1,2\}$ and the labels of the blocks of $g$ meeting $A_i$ form the
same word $z\in\Gamma_{\le u}^+$ for $i=1$ and $i=2$.
Set $B=b_2-b_1$ and $Z=-(b_2+a+9u)$. Since
$-Z=b_2+a+9u\le -mu/8$ and $-Z-9u-B=b_1+a\ge -mu/4$,
we obtain~\eqref{eq-place}. For $a=0$, the interval $A_i$ starts at the
block boundary $b_i$, so the factor of $\hat{g}$ on $A_i$ is the prefix
of $\rho^*(z)$ of length $9u$. For $a=-9u$ the interval $A_i$ ends at
the block boundary $b_i$ and the factor of $\hat{g}$ on $A_i$ is the
suffix of $\rho^*(z)$ of length $9u$. This holds for $i=1$ and $i=2$.
Since $A_2=\Int{-Z-9u}{-Z}$ and
$A_1=-B+A_2$, this proves~\eqref{eq-equal}.

To compute $Z$ and $B$, we first compute the block boundaries of $g$
by taking prefix sums of the symbol lengths in $vw$ and
subtracting $\ell(v)$. For all pairs of these boundaries $b_1,b_2$
with $b_2-b_1\ge9u$ and both choices of $a\in\{-9u,0\}$ we test
in parallel whether $A_1,A_2\subseteq\Int{-mu/4}{-mu/8}$.
If so, we determine the first and last blocks meeting each interval
and compare the corresponding factors of $vw$ symbol by symbol
in parallel. There are at most $2(|vw|+1)^2$ triples $(b_1,b_2,a)$
to consider.
We choose the lexicographically least triple satisfying the two
inclusions and yielding equal sequences of labels, and compute $Z$
and $B$ as above. All these operations are in $\TC^0$.
\end{proof}

Fix $Z,B\in\N$ as in Lemma~\ref{lem-distance} and define the intervals
\begin{equation} \label{eq:IandJ}
I=[-Z-5u,Z+5u], \qquad J=[-Z-4u,Z+4u].
\end{equation}
By \eqref{eq-place} and $g, h \in \CG_u$, the following comparisons $\gamma',\gamma'':I\to\Al^2$ are well-defined:
\begin{equation} \label{eq:gamma'_gamma''}
\gamma'(y)=(\hat{g}[y],\hat{g}[y-B]), \qquad \gamma''(y)=(\hat{h}[y-B],\hat{h}[y]).
\end{equation}
Set $\mu'=\mu(\gamma')$ and $\mu''=\mu(\gamma'')$.
By~\eqref{eq-place}, $y$ and $y-B$ are positions of both $\hat{g}$ and
$\hat{h}$ for every $y\in I$.
The order of the two letters in $\gamma''(y)$ will be used in the
proof of Lemma~\ref{lem-common}.
For $x\in[-Z,Z]$ and $d\in\Delta_u$ we have $x,x+d\in J$.
We extend $J$ by $u$ on both sides to obtain $I$ so that the
test intervals at scale $u'$ used in the following proof are contained in $I$.

\begin{lemma}\label{lem-self}
Given all tables for $(t,u')$ and $(s,t)$ and the $u'$-frontiers of $g$ and $h$, one can construct in $\TC^0$ 
test lists $\tests'\in\Rep_s(\gamma',J)$ and $\tests''\in\Rep_s(\gamma'',J)$ of length at most $3|\CG_s|^2 = \mathcal{O}(n^6)$. 
\end{lemma}
\begin{proof}
For the construction of $\tests'$ let $c=g\in\CG_u$ and $\gamma=\gamma'$.
For the construction of $\tests''$ let $c=h\in\CG_u$ and $\gamma=\gamma''$.
Let 
\[ 
\partial_{u'} c\cap[-Z-4u-u',Z+4u] = \{ z_1, \ldots, z_l \} \text{ with } z_1<\cdots<z_l.
\]
From $u'<u$ and~\eqref{eq-place} we get
$|z_i-B|\le Z+4u+u'+B\le Z+9u+B\le mu/4$ for $i\in[1,l]$.
Hence, by~\eqref{eq-beta},
\[ b=\lfloor z_i-B\rfloor_{\partial_{u'} c}\in\partial_{u'} c \]
is well defined and satisfies $0\le z_i-B-b<u'$. Hence, we can define the following tests at scale $u'$:
\[
e_i= \begin{cases}
(g_{u',z_i},g_{u',b},z_i,b+B)\in\Et_{u'} & \text{for } L', \\
(h_{u',b},h_{u',z_i},b+B,z_i)\in\Et_{u'} & \text{for } L''.
\end{cases}
\]
We define $L=e_1 e_2 \cdots e_l$. We will next show that $L \in\Rep_{u'}(\gamma,J)$.

We have $a_i=z_i$ for $L'$ and $a_i=b+B$ for $L''$. In both cases $z_i-u'<a_i\le z_i$
and hence $|a_i| \leq |z_i|+|u'| \leq Z + 4u + 2u'$.
Since $mu'=u$,
we have $2u'+mu'/2\le u$ and hence
\[ I_i= I_{e_i} = a_i+[-mu'/2,mu'/2]\subseteq [-Z-5u,Z+5u] \subseteq I.
\]
For $y\in I_i$ we have $\hat{c}_{u',z_i}[y-z_i]=\hat{c}[y]$ and
$\hat{c}_{u',b}[y-(b+B)]=\hat{c}[y-B]$ by \eqref{eq:g_sa}. By the order of the two contexts
in $e_i$, this gives $\gamma_{e_i}=\gamma\rest_{I_i}$ for $L'$ as well as $L''$.

For each $y\in J$ we have $|y|\le mu/4$ by~\eqref{eq-place}.
Hence $z :=\lfloor y\rfloor_{\partial_{u'} c}$ satisfies
$-Z-4u-u'\le z\le Z+4u$ and $0\le y-z<u'$ by~\eqref{eq-beta}.
Thus $z=z_i$ for some $i\in[1,l]$ and $0\le y-a_i<2u'$.
In particular, $y\in a_i+\Delta_{u'}$. By Lemma~\ref{lem-sufficient},
$\tests=e_1\cdots e_l\in\Rep_{u'}(\gamma,J)$.

For each $i\in[1,l]$ let $e=e_i$ and apply Lemma~\ref{lem-compose}
to the scales $s<t<u'$, the contexts $g_e,h_e$ and the singleton
interval $\{a_e-b_e\}\subseteq\Delta_{u'}$. Hence, $a=b=a_e-b_e$ in 
Lemma~\ref{lem-compose}, so that $b-a=0\le\min\{\sigma_{s,t},\sigma_{t,u'}\}$.
Evaluating the resulting parameterized test list at $a_e-b_e$ yields a test list 
from $\Rep_s(\gamma_{u'}[g_e,h_e,a_e-b_e],\Delta_{u'})$ by \eqref{eq-interval}.
Translating this list by $a_e$ gives a list
$\tests_i\in\Rep_s(\gamma_{e},a_e+\Delta_{u'})$ by~\eqref{eq-translate}.
By Lemma~\ref{lem-product} with $A = J$ we have
$\tests_1\cdots\tests_l\in\Rep_s(\gamma,J)$.
Let $\mathcal U$ be the coarsest valid partition of
$[1,|\tests_1\cdots\tests_l|]$ and take
$\keep_{\mathcal U}(\tests_1\cdots\tests_l)$ as $\tests'$, respectively $\tests''$. By Lemmas~\ref{lem-selection-size} and~\ref{lem-shorten}, $|L'|, |L''| \leq 3|\CG_s|^2$ and 
$L' \in \Rep_s(\gamma',J)$
and $L'' \in \Rep_s(\gamma'',J)$.
All indices $i\in[1,l]$ can be treated in parallel. As at the end of the proof of
Lemma~\ref{lem-small}, we obtain
$l\le|\partial_{u'}c|\le 2(m+1)(u/u')(2n+1)=\bigO(n^3)$
since $u/u'=m$.
\end{proof}

\subsection{The exceptional keys}

Write $\tests'=e_1\cdots e_{l'} \in\Rep_s(\gamma',J)$ and
$\tests''=f_1\cdots f_{l''} \in\Rep_s(\gamma'',J)$ for the lists from Lemma~\ref{lem-self}. 
We define the set of \emph{exceptional keys} $E$ as
\begin{equation}
E = \{ d_0 \in K_{s,u} : \exists i\in[1,l'], j\in[1,l''] :  |d_0-(a_{f_j}-a_{e_i})|\le9s \} \subseteq K_{s,u}.
 \label{eq-exception}
\end{equation}

\begin{lemma}\label{lem-exceptional}
We have $|E| = \bigO(n^{13})$ and the set $E$ can be computed in $\TC^0$ from $\tests'$ and $\tests''$.
\end{lemma}

\begin{proof}
Since $p_{s,u}\le\log n$, we have $\tau_{s,u}\ge s/2^{p_{s,u}}\ge s/n$ by \eqref{def:tau-sigma}.
For all $i\in[1,l']$, $j\in[1,l'']$ there are at most $18s+1$ elements $d$ with $|d-(a_{f_j}-a_{e_i})|\le9s$ and among them
there are at most
$18n+1$ multiples of $\tau_{s,u}$.
Hence $|E|\le l'l''(18n+1)=\bigO(n^{13})$ by~\eqref{eq-grid} and Lemma~\ref{lem-self}.
For each $(i,j)\in[1,l']\times[1,l'']$ we compute
$\tau_{s,u}\lceil(a_{f_j}-a_{e_i}-9s)/\tau_{s,u}\rceil$
and the next $18n$ multiples of $\tau_{s,u}$ in parallel.
We mark the multiples in $\Delta_u$ satisfying~\eqref{eq-exception}.
By Lemma~\ref{lem-sublist} we can extract the sublist of marked
multiples and remove duplicates. All steps are in $\TC^0$.
\end{proof}

For each $d_0\in E$ let $a,b\in\Delta_u$ with
$[a,b]=\Delta_{s,u}(d_0)$. By~\eqref{eq-grid} we have
$b-a\le2\sigma_{s,u}$. Since $p_{s,t},p_{t,u}\le p_{s,u}-1$ and $s<t$,
we obtain $2\sigma_{s,u}\le\lfloor s/2^{p_{s,u}-1}\rfloor
\le\min\{\sigma_{s,t},\sigma_{t,u}\}$.
Hence Lemma~\ref{lem-compose} applied to the scales $s<t<u$,
the contexts $g,h$ and the interval $[a,b]$ allows us to compute in $\TC^0$ the list
$\Tabs_{s,u}[g,h,d_0]$ satisfying~\eqref{eq-table}.

The reason for~\eqref{eq-exception} is the following implication
for $d_0\in K_{s,u}$ and $d\in \Delta_{s,u}(d_0)$.
\begin{equation}
 \mu',\mu''\in J,\quad \mu''=\mu'+d
 \quad\Longrightarrow\quad d_0\in E.
 \label{eq-aligned}
\end{equation}
To see this, assume that $\mu',\mu''\in J$ and $\mu''=\mu'+d$.
By Lemma~\ref{lem-self} and \eqref{point-B} there are $i\in[1,l']$
and $j\in[1,l'']$ such that $|\mu'-a_{e_i}|\le4s$
and $|\mu''-a_{f_j}|\le4s$. Hence, $|d - (a_{f_j} - a_{e_i})| = |(\mu''-\mu') - (a_{f_j} - a_{e_i})| \le 8s$.
Together with $d\in \Delta_{s,u}(d_0)$, i.e.,
$|d-d_0|\le\sigma_{s,u}\le s$ by \eqref{eq-grid}, this gives~\eqref{eq-exception}. To enumerate
$E$ we only need the origins of the tests in $\tests'$
and $\tests''$. In particular the circuit need not determine
$\mu'$ or $\mu''$.

For all $d_0\in K_{s,u}\setminus E$ we set
$\Tabs_{s,u}[g,h,d_0]=\tests$, where $\tests\in\pEt_s^*$
is defined as follows. Set
\begin{equation}
 \begin{aligned}
 P'&=\{i\in[1,l']:I_{e_i}\cap[-8u,8u]\ne\emptyset\},\\
 P''&=\{j\in[1,l'']:I_{f_j}\cap[-8u,8u]\ne\emptyset\}.
 \end{aligned}
 \label{eq-intersect}
\end{equation}
Let $k'=|P'|\in\Nz$ and $k''=|P''|\in\Nz$.

We now produce a parameterized test list $\tests$.
We start with the empty list $L$. For each $i\in P'$ in increasing
order, let $e=e_i$ and append
$(g_e,h_e,a_e,b_e,0,0)$ to $\tests$.
This parameterized test evaluates to $e_i$ for every $d\in\Z$.
Then for each $j\in P''$ in increasing order, let $f=f_j$ and append
$(g_f,h_f,a_f,b_f,-1,-1)$ to $\tests$.
Its evaluation at $d\in\Z$ is
\begin{equation}
 f_{j,d} := -d+f_j=(g_f,h_f,a_f-d,b_f-d)\in\Et_s.
 \label{eq-second}
\end{equation}
Let $i_1<\cdots<i_{k'}$ and $j_1<\cdots<j_{k''}$ be the elements
of $P'$ and $P''$, respectively. Then
\[ \tests(d)=e_{i_1}\cdots e_{i_{k'}} f_{j_1,d}\cdots f_{j_{k''},d}.\]
By~\eqref{eq-second}, for every $j\in P''$ we have
$I_{f_{j,d}}=-d+I_{f_j}$, $\mu_{f_{j,d}}=\mu_{f_j}-d$ and
$\pi_{f_{j,d}}=\pi_{f_j}$ if $\mu_{f_j}<\infty$.

\begin{lemma}\label{lem-common-size}
We have $|\tests|=\bigO(n^6)$ and $L$ can be computed in $\TC^0$ from $\tests'$ and $\tests''$.
\end{lemma}

\begin{proof}
By Lemma~\ref{lem-self} we have
$|\tests|=k'+k''\le l'+l''\le6|\CG_s|^2=\bigO(n^6)$.
By~\eqref{eq-intersect}, the positions in $P'\cup(l'+P'')$ 
are precisely those carrying in the list $\tests'\tests''$ a test $e\in\Et_s$ with $|a_e|\le8u+ms/2$.
Hence we can compute the characteristic vector of this set in $\TC^0$.
In $\tests'\tests''$ we extend the first $l'$ tests by the coefficients
$(0,0)$ and the remaining $l''$ tests by $(-1,-1)$.
Applying Lemma~\ref{lem-sublist} to the resulting list and this vector
yields $\tests$ in $\TC^0$.
\end{proof}

\begin{lemma}\label{lem-common}
Let $d_0\in K_{s,u}\setminus E$ and
$d\in \Delta_{s,u}(d_0)$. Then
$\tests(d)\in\Rep_s(\gamma_u[g,h,d],\Delta_u)$.
\end{lemma}

\begin{proof}
Fix $d_0\in K_{s,u}\setminus E$ and
$d\in \Delta_{s,u}(d_0)$.
Set $\mu=\mu(\gamma_u[g,h,d])\in \Lambda_u\cup\{\infty\}$. 
For every $e\in\Et_s$, the interval $I_e$ has diameter $ms\le mu'=u$. By~\eqref{eq-intersect},
$I_{e_i}\subseteq[-8u-ms,8u+ms]$ for every $i\in P'$, and the
same holds for $I_{f_j}$ for every $j\in P''$. Since
$8u+ms+|d|\le13u\le Z$ by~\eqref{eq-place}, it follows
from~\eqref{eq-second} that all test intervals $I_{e_i}$ and $I_{f_{j,d}}$ of $\tests(d)$ are
contained in $[-Z,Z]\subseteq [-mu/4,mu/4] \subseteq \Lambda_u$. Since 
 $\Delta_u\subseteq[-Z,Z]$ (by \eqref{eq-place}), conditions
\eqref{point-A} and \eqref{point-B} hold for $L(d)$ and
$\Rep_s(\gamma_u[g,h,d],\Delta_u)$
 if $\mu<-Z$. Assume now that $\mu\ge-Z$.

We first show that $\mu'\ge-Z$ and $\mu''\ge-Z+d$.
For $\mu'$ this follows from~\eqref{eq-equal} and \eqref{eq:gamma'_gamma''}.
For $y\in\Int{-Z-5u}{-Z+d}$ we have
$y-d\in\Int{-Z-9u}{-Z}$ since $|d|\le4u$. Moreover,
$-mu/2\le y-d-B<y-d<-Z\le\mu$ by~\eqref{eq-place}.
Thus $\hat{h}[y]=\hat{g}[y-d]=\hat{g}[y-d-B]=\hat{h}[y-B]$ by the definition of $\mu$
and~\eqref{eq-equal}, which yields $\mu''\ge-Z+d$.

Set $x=\min\{\mu,\mu',\mu''-d\}\in\Z\cup\{\infty\}$.
By \eqref{point-A} for $\tests'$ and $\tests''$ and~\eqref{eq-second}, we have
$\mu_{e_i}\ge\mu'\ge x$ for all $i\in P'$ and
$\mu_{f_{j,d}}=\mu_{f_j}-d\ge\mu''-d\ge x$ for all $j\in P''$.
If $x>Z$, then $\mu\notin \Delta_u$. Since all test intervals $I_{e_i}$ and $I_{f_{j,d}}$
are contained
in $[-Z,Z]$, we have $\mu_{e_i}=\infty$ for all $i\in P'$ and
$\mu_{f_{j,d}}=\infty$ for all $j\in P''$. Thus \eqref{point-A} and \eqref{point-B} hold
for $L(d)$ and $\Rep_s(\gamma_u[g,h,d],\Delta_u)$.

Suppose now $x\le Z$. Since $x\ge-Z$, we have 
\begin{equation} \label{eq:x,x+d_in_J}
x,x+d\in [-Z-4u,Z+4u] = J
\end{equation}
 by \eqref{eq:IandJ}.
Moreover, $-mu/2\le x-B<x\le\mu$ by~\eqref{eq-place} and $B>0$.
Hence $\hat{g}[x-B]=\hat{h}[x+d-B]$. For $a=\hat{g}[x-B],b=\hat{g}[x],c=\hat{h}[x+d]\in\Al$
we obtain with \eqref{eq:gamma_s} and \eqref{eq:gamma'_gamma''}
\begin{equation*}
 \gamma_u[g,h,d](x)=(b,c),\qquad \gamma'(x)=(b,a),\qquad \gamma''(x+d)=(a,c).
 \label{eq-three}
\end{equation*}
Figure~\ref{fig-three} illustrates these three comparisons.

\begin{figure}[t]
\centering
\begin{tikzpicture}[x=1mm,y=1mm,font=\small,
    group/.style={decorate,decoration={brace,amplitude=1.4mm}},
    comparison/.style={line width=.8pt,>={Stealth[length=2mm]}}]
  \definecolor{context}{RGB}{26,83,115}
  \definecolor{offset}{RGB}{163,53,22}
  \foreach \y/\word/\sym in {26/g/b,0/h/c} {
    \begin{scope}[yshift=\y mm]
      \node[left=2mm] at (0,3) {$\hat{\word}$};
      \fill[black!4] (0,0) rectangle (128,6);
      \foreach \p in {4,10,24,36,42,48,76,82,88,100,106,122}
        \draw[black!60] (\p,0) -- (\p,6);
      \foreach \p in {17,62,114}
        \node at (\p,3) {$\cdots$};
      \draw (0,0) rectangle (128,6);
      \draw[context,fill=context!15,thick] (24,0) rectangle (36,6);
      \draw[offset,fill=offset!9,thick] (88,0) rectangle (100,6);
      \node at (30,3) {$a$};
      \node at (94,3) {$\sym$};
    \end{scope}
  }
  \draw[group] (30,38) -- (94,38) node[midway,above=1.4mm] {$B$};
  \node[above=.6mm] at (30,32) {$x-B$};
  \node[above=.6mm] at (94,32) {$x$};
  \node[below=.9mm] at (30,0) {$x+d-B$};
  \node[below=.9mm] at (94,0) {$x+d$};
  \draw[comparison,context,->] (91,26) -- (91,21) -- (33,21) -- (33,26);
  \node[context,fill=white,inner sep=.8mm] at (62,21) {$\gamma'(x)=(b,a)$};
  \draw[comparison,context,->] (33,6) -- (33,11) -- (91,11) -- (91,6);
  \node[context,fill=white,inner sep=.8mm] at (62,11) {$\gamma''(x+d)=(a,c)$};
  \draw[context,densely dashed] (30,26) -- (30,6)
    node[midway,fill=white,inner sep=.7mm,font=\normalsize\boldmath] {$=$};
  \draw[comparison,offset,->] (94,26) -- (94,6)
    node[midway,right=1mm] {$\gamma_u[g,h,d](x)=(b,c)$};
\end{tikzpicture}
\caption{The three comparisons in the proof of Lemma~\ref{lem-common}.
Each arrow points from the first letter of the ordered pair to the second.
The two letters on the left coincide since $x-B<\mu$. If $b\ne a$
and $c\ne a$, then $\mu''=x+d=\mu'+d$ and hence $d_0\in E$
by~\eqref{eq-aligned}.}
\label{fig-three}
\end{figure}
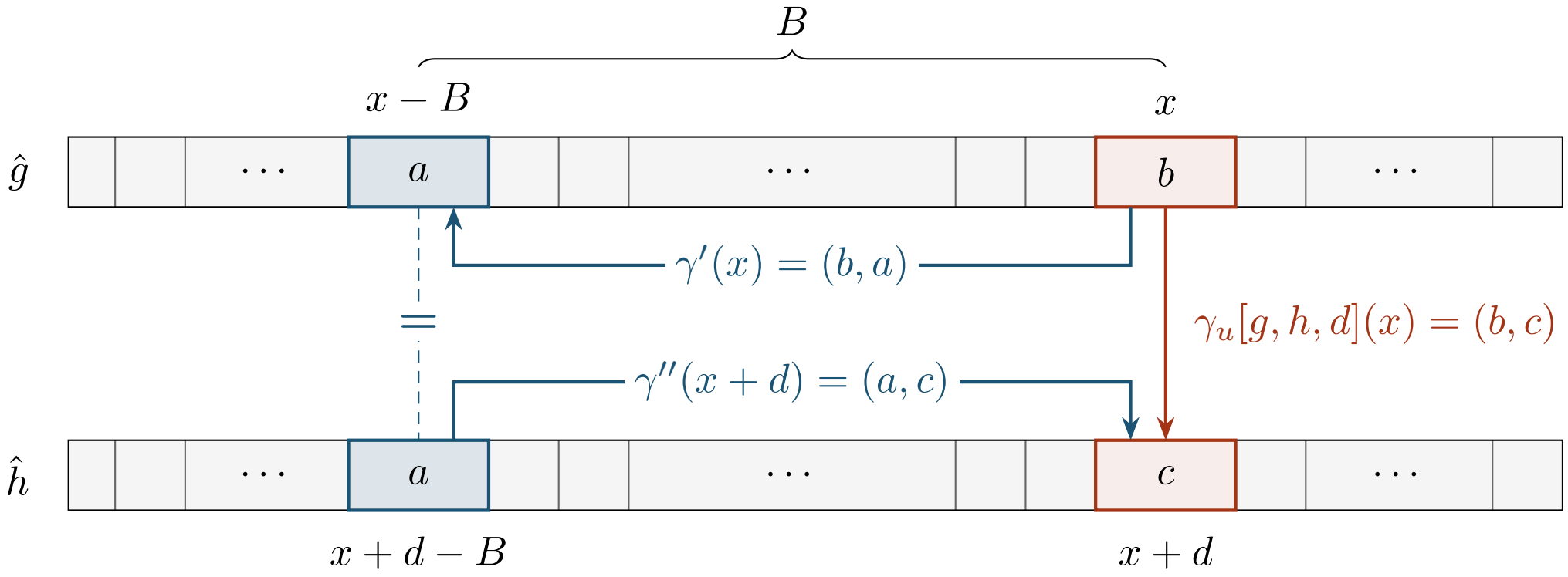

By the definition of $x$ we have $b\ne a$ or
$c\ne a$. If both inequalities hold, then $\mu'=x$ and
$\mu''=x+d$, i.e., $\mu'' = \mu'+d$. Since $x,x+d \in J$, \eqref{eq-aligned}
implies $d_0 \in E$, which is a contradiction.
Thus $b\ne c$, $\mu=x$ and $\pi(\gamma_u[g,h,d]) = (b,c)$. More precisely, if $b\ne a=c$,
then $\mu'=x<\mu''-d$ and $\pi(\gamma')=(b,c)$.
If $c\ne a=b$, then $\mu''-d=x<\mu'$ and
$\pi(\gamma'')=(b,c)$.

If $\mu_{e_i}=x$ for some $i\in P'$, then $\mu'=x$ and
$\pi_{e_i}=\pi(\gamma')=(b,c) = \pi(\gamma_u[g,h,d])$ by \eqref{point-A} for $\tests'$.
If $\mu_{f_{j,d}}=x$ for some $j\in P''$, then
$\mu_{f_j}=\mu''=x+d$. Hence
$\pi_{f_{j,d}}=\pi(\gamma'')=(b,c) = \pi(\gamma_u[g,h,d])$ by \eqref{point-A} for
$\tests''$ and~\eqref{eq-second}. This proves \eqref{point-A}.

For \eqref{point-B} assume $x\in \Delta_u$. Then $x,x+d\in[-8u,8u]$ since
$|d|\le4u$. If $\mu'=x$, then $\mu' \in J$ by \eqref{eq:x,x+d_in_J} and
 \eqref{point-B} for $\tests'$ gives
an index $i\in[1,l']$ with $\mu_{e_i}=x$ and $x-a_{e_i}\in\Delta_s$.
Since $x\in I_{e_i} \cap [-8u,8u]$, we have $i\in P'$ by~\eqref{eq-intersect}.
Thus $\tests(d)$ contains the test $e_i$.
Otherwise $\mu''=x+d \in J$ by \eqref{eq:x,x+d_in_J} and \eqref{point-B} for $\tests''$ gives an index
$j\in[1,l'']$ with $\mu_{f_j}=x+d$ and $x+d-a_{f_j}\in\Delta_s$.
Since $x+d\in I_{f_j} \cap [-8u,8u]$, we have $j\in P''$ by~\eqref{eq-intersect}.
Thus $\tests(d)$ contains the test $f_{j,d}$.
By~\eqref{eq-second}, $\mu_{f_{j,d}}=x$ and
$x-a_{f_{j,d}}=x+d-a_{f_j}\in\Delta_s$.
\end{proof}
The following lemma summarizes the overall achievement of this section.
\begin{lemma}\label{lem-large}
Given $\Tabs_{t,u}[g,h]$, all tables for $(s,t)$ and $(t,u')$ and the
$u'$-frontiers of $g$ and $h$, one can compute in $\TC^0$ a table
$\Tabs_{s,u}[g,h]$ satisfying~\eqref{eq-table}. The table is represented by at most
$1+|E|=\bigO(n^{13})$ parameterized test lists of length $\bigO(n^6)$ each.
\end{lemma}

\begin{proof}
This follows from Lemmas~\ref{lem-distance}--\ref{lem-common} and the parallel
application of Lemma~\ref{lem-compose} to the intervals $\Delta_{s,u}(d_0)$
for all $d_0\in E$. We store the common list $\tests$ only if
$K_{s,u}\setminus E\ne\emptyset$. Since $\tau_{s,u}$ divides $u$,
we have $|K_{s,u}|=8u/\tau_{s,u}+1$ by~\eqref{eq-grid}.
Hence we can test $|E|<|K_{s,u}|$ in $\TC^0$.
Figure~\ref{fig-table} in the appendix shows the flow of information.
Every grey box represents a $\TC^0$-computation, except of the box for computing the $u'$-frontiers of $g$ and $h$, which are
part of the input in the lemma.\footnote{Since $u/u'=m$, line~\ref{line-frontiers} of our main algorithm (Algorithm~\ref{alg}) computes the $u'$-frontiers
of $g$ and $h$ in $\TC^1$ by Lemma~\ref{lem-front}(c).}
\end{proof}

\section{Proof of Theorem~\ref{thm-main}}\label{sec-alg}

\begin{algorithm}[t]
\SetArgSty{textnormal}
\SetKwFor{ForPar}{for all}{do in parallel}{end for}
\ForPar{$u\in\Sc$\nllabel{line-scales}}{
  compute $\CG_u$ in $\TC^1$ by Lemma~\ref{lem-front}(c)\nllabel{line-contexts}\;
  \ForPar{$(v,w)\in\CG_u$ and $s\in\Sc$ with $1\le u/s\le m^2$}{
    compute $\front_s(vw)$ in $\TC^1$ by Lemma~\ref{lem-front}(c)\nllabel{line-frontiers}\;
  }
}
\ForPar{$s,u\in\Sc$ with $s<u$\nllabel{line-pairs}}{
  \ForPar{$i\in[0,\log n]$}{
    test in $\TC^0$ whether $\log u-\log s\le 2^{i+1}(10+\log n)$\;
  }
  compute $p_{s,u}$ in $\TC^0$ as the least $i$ satisfying this inequality\nllabel{line-round-index}\;
}
\For{$p\gets 0$ \KwTo $\log n$\nllabel{line-rounds}}{
  \ForPar{$s,u\in\Sc$ with $s<u$ and $p_{s,u}=p$\nllabel{line-round-pairs}}{
    \ForPar{$g,h\in\CG_u$\nllabel{line-context-pairs}}{
      \lIf{$p=0$}{construct $\Tabs_{s,u}[g,h]$ in $\TC^0$ by Lemma~\ref{lem-small}\nllabel{line-small}}
      \lElse{construct $\Tabs_{s,u}[g,h]$ in $\TC^0$ by Lemma~\ref{lem-large}\nllabel{line-large}}
    }
  }
}
\caption{The high-level structure of the parallel algorithm for computing all tables} \label{alg}
\end{algorithm}

We can now outline our parallel algorithm for the equality problem for straight-line programs.
The heart of the algorithm is the computation of the tables by Algorithm~\ref{alg}.
Since $\log m=10+\log n$ by~\eqref{eq-const}, lines~\ref{line-pairs}--\ref{line-round-index}
compute $p_{s,u}$ as defined in~\eqref{def:psu}.
The correctness of the algorithm follows from Lemmas~\ref{lem-small} and~\ref{lem-large}. Note that
when using Lemma~\ref{lem-large} in line~\ref{line-large}, all tables for $(s,t)$, $(t,u')$ and $(t,u)$ are available
since $p_{s,t}, p_{t,u'}, p_{t,u} < p_{s,u}$, see \eqref{eq:smaller-tables-available}.

Let us next argue that the algorithm stores $\mathsf{poly}(n)$ many bits at every state.
There are at most $n$ scales and $\bigO(n^3)$ contexts per scale
by Lemma~\ref{lem-front}. Since the loop in line~\ref{line-round-pairs}
considers each pair of scales $s<u$ only in round $p_{s,u}$,
the loop in line~\ref{line-context-pairs} yields $\bigO(n^8)$ tables $\Tabs_{s,u}[g,h]$ in total.
For $p_{s,u}=0$ (line~\ref{line-small}) each table $\Tabs_{s,u}[g,h]$ stores $8u/s+1=\bigO(n^2)$ parameterized test lists
of length $\bigO(n^4)$ by Lemma~\ref{lem-small}. For $p_{s,u}>0$ we store at most $1+|E|=\bigO(n^{13})$ parameterized test lists of
length $\bigO(n^6)$ by Lemma~\ref{lem-large}. This gives $\bigO(n^8\cdot n^{13}\cdot n^6)=\bigO(n^{27})$
stored parameterized tests with multiplicity.
Finally, by Lemma~\ref{lem-test-bits}, the $\bigO(n^{27})$ stored parameterized
tests require $\bigO(n^{28})$ bits in total.

All parallel loops in Algorithm~\ref{alg} range over domains of size
$\mathsf{poly}(n)$. Hence, by Lemmas~\ref{lem-small} and~\ref{lem-large},
each iteration of the loop in line~\ref{line-rounds} can be implemented by
a $\TC^0$-circuit of size polynomial in $n$.
Together with the $\TC^1$-computation in lines~\ref{line-scales}--\ref{line-frontiers}
and the $\TC^0$-computation in lines~\ref{line-pairs}--\ref{line-round-index},
the $\log n+1$ rounds yield a $\TC^1$-circuit for Algorithm~\ref{alg}.
Logspace uniformity of the circuit can be easily shown using standard arguments.

Let $c_1,c_2\in\CG_N$ be the contexts from \eqref{eq:context-c_1-c_2} 
and $\gamma=\gamma_N[c_1,c_2,0]$ as in Lemma~\ref{lem-output}. 
Since $0\in\Delta_{1,N}(0)$, \eqref{eq-table} yields
$\tests=\Tabs_{1,N}[c_1,c_2,0](0)\in\Rep_1(\gamma,\Delta_N)$.
Thus Theorem~\ref{thm-main} follows from Lemma~\ref{lem-output}. \qed

%

\section{Open problems}

We proved that the equivalence problem for SLPs belongs to $\TC^1$. It is easy to see that the 
equivalence problem for SLPs over a unary alphabet is complete for the logspace counting class $\CeqL$.
This follows from the corresponding result for variable-free positive addition circuits
(see~\cite[Section~2.2]{KoenigLohrey2018Nilpotent}) by identifying $\ep$ with $0$, the unique terminal
with $1$ and concatenation with addition.
For a non-unary alphabet we do not have a better lower bound at the moment. This leaves room for improving our upper bound
of $\TC^1$.

\paragraph{Disclosure of AI use.}
A first proof of Theorem~\ref{thm-main} was obtained with the help of GPT-6.3 Astra. The authors simplified the proof and improved its presentation. 
Apart from that GPT-6.3 Astra was used for improving the final presentation and eliminating typos.
The authors take full responsibility for the final content of the paper.


\begin{thebibliography}{10}

\bibitem{AllenderOgihara1996}
Eric Allender and Mitsunori Ogihara.
\newblock Relationships among {PL}, \#{L}, and the determinant.
\newblock {\em RAIRO -- Theoretical Informatics and Applications}, 30(1):1--21,
  1996.
\newblock \href{https://doi.org/10.1051/ita/1996300100011}{\textsc{doi}
  \texttt{10.1051/ita/1996300100011}}.

\bibitem{BalajiEtAl2021}
Nikhil Balaji, Sylvain Perifel, Mahsa Shirmohammadi, and James Worrell.
\newblock Cyclotomic identity testing and applications.
\newblock In {\em Proceedings of the 2021 International Symposium on Symbolic
  and Algebraic Computation, {ISSAC} 2021}, pages 35--42. ACM, 2021.
\newblock \href{https://doi.org/10.1145/3452143.3465530}{\textsc{doi}
  \texttt{10.1145/3452143.3465530}}.

\bibitem{BassinoEtAl2020}
Fr{\'e}d{\'e}rique Bassino, Ilya Kapovich, Markus Lohrey, Alexei Miasnikov,
  Cyril Nicaud, Andrey Nikolaev, Igor Rivin, Vladimir Shpilrain, Alexander
  Ushakov, and Pascal Weil.
\newblock {\em Complexity and Randomness in Group Theory: {GAGTA} Book 1}.
\newblock De Gruyter, Berlin, Boston, 2020.
\newblock \href{https://doi.org/10.1515/9783110667028}{\textsc{doi}
  \texttt{10.1515/9783110667028}}.

\bibitem{BeaudryEtAl1997}
Martin Beaudry, Pierre McKenzie, Pierre P{\'e}ladeau, and Denis Th{\'e}rien.
\newblock Finite monoids: From word to circuit evaluation.
\newblock {\em SIAM Journal on Computing}, 26(1):138--152, 1997.
\newblock \href{https://doi.org/10.1137/S0097539793249530}{\textsc{doi}
  \texttt{10.1137/S0097539793249530}}.

\bibitem{BilleEtAl2015}
Philip Bille, Gad~M. Landau, Rajeev Raman, Kunihiko Sadakane, Srinivasa~Rao
  Satti, and Oren Weimann.
\newblock Random access to grammar-compressed strings and trees.
\newblock {\em SIAM Journal on Computing}, 44(3):513--539, 2015.
\newblock \href{https://doi.org/10.1137/130936889}{\textsc{doi}
  \texttt{10.1137/130936889}}.

\bibitem{CharikarEtAl2005}
Moses Charikar, Eric Lehman, Ding Liu, Rina Panigrahy, Manoj Prabhakaran, Amit
  Sahai, and Abhi Shelat.
\newblock The smallest grammar problem.
\newblock {\em IEEE Transactions on Information Theory}, 51(7):2554--2576,
  2005.
\newblock \href{https://doi.org/10.1109/TIT.2005.850116}{\textsc{doi}
  \texttt{10.1109/TIT.2005.850116}}.

\bibitem{GanardiJezLohrey2021}
Moses Ganardi, Artur Je{\.z}, and Markus Lohrey.
\newblock Balancing straight-line programs.
\newblock {\em Journal of the {ACM}}, 68(4):27:1--27:40, 2021.
\newblock \href{https://doi.org/10.1145/3457389}{\textsc{doi}
  \texttt{10.1145/3457389}}.

\bibitem{HAB2002}
William Hesse, Eric Allender, and David A.~Mix Barrington.
\newblock Uniform constant-depth threshold circuits for division and iterated
  multiplication.
\newblock {\em Journal of Computer and System Sciences}, 65(4):695--716, 2002.
\newblock \href{https://doi.org/10.1016/S0022-0000(02)00025-9}{\textsc{doi}
  \texttt{10.1016/S0022-0000(02)00025-9}}.

\bibitem{HirshfeldJerrumMoller1996}
Yoram Hirshfeld, Mark Jerrum, and Faron Moller.
\newblock A polynomial algorithm for deciding bisimilarity of normed
  context-free processes.
\newblock {\em Theoretical Computer Science}, 158(1--2):143--159, 1996.
\newblock \href{https://doi.org/10.1016/0304-3975(95)00064-X}{\textsc{doi}
  \texttt{10.1016/0304-3975(95)00064-X}}.

\bibitem{Jez2015}
Artur Je{\.z}.
\newblock Faster fully compressed pattern matching by recompression.
\newblock {\em ACM Transactions on Algorithms}, 11(3):20:1--20:43, 2015.
\newblock \href{https://doi.org/10.1145/2631920}{\textsc{doi}
  \texttt{10.1145/2631920}}.

\bibitem{KarpinskiRytterShinohara1995}
Marek Karpinski, Wojciech Rytter, and Ayumi Shinohara.
\newblock Pattern-matching for strings with short descriptions.
\newblock In {\em Combinatorial Pattern Matching, {CPM} 1995}, volume 937 of
  {\em Lecture Notes in Computer Science}, pages 205--214. Springer, 1995.
\newblock \href{https://doi.org/10.1007/3-540-60044-2\_44}{\textsc{doi}
  \texttt{10.1007/3-540-60044-2\_44}}.

\bibitem{Kausch2017}
Jonathan Kausch.
\newblock {\em The parallel complexity of certain algorithmic problems in group
  theory}.
\newblock PhD thesis, Universit{\"a}t Stuttgart, 2017.
\newblock \href{https://doi.org/10.18419/opus-9152}{\textsc{doi}
  \texttt{10.18419/opus-9152}}.

\bibitem{KoenigLohrey2018Nilpotent}
Daniel K{\"o}nig and Markus Lohrey.
\newblock Evaluation of circuits over nilpotent and polycyclic groups.
\newblock {\em Algorithmica}, 80(5):1459--1492, 2018.
\newblock \href{https://doi.org/10.1007/s00453-017-0343-z}{\textsc{doi}
  \texttt{10.1007/s00453-017-0343-z}}.

\bibitem{KoenigLohrey2018}
Daniel K{\"o}nig and Markus Lohrey.
\newblock Parallel identity testing for skew circuits with big powers and
  applications.
\newblock {\em International Journal of Algebra and Computation},
  28(6):979--1004, 2018.
\newblock \href{https://doi.org/10.1142/S0218196718500431}{\textsc{doi}
  \texttt{10.1142/S0218196718500431}}.

\bibitem{Lifshits2007}
Yury Lifshits.
\newblock Processing compressed texts: A tractability border.
\newblock In {\em Combinatorial Pattern Matching, {CPM} 2007}, volume 4580 of
  {\em Lecture Notes in Computer Science}, pages 228--240. Springer, 2007.
\newblock \href{https://doi.org/10.1007/978-3-540-73437-6\_24}{\textsc{doi}
  \texttt{10.1007/978-3-540-73437-6\_24}}.

\bibitem{LifshitsLohrey2006}
Yury Lifshits and Markus Lohrey.
\newblock Querying and embedding compressed texts.
\newblock In {\em Mathematical Foundations of Computer Science 2006}, volume
  4162 of {\em Lecture Notes in Computer Science}, pages 681--692. Springer,
  2006.
\newblock \href{https://doi.org/10.1007/11821069\_59}{\textsc{doi}
  \texttt{10.1007/11821069\_59}}.

\bibitem{Lohrey2012}
Markus Lohrey.
\newblock Algorithmics on {SLP}-compressed strings: A survey.
\newblock {\em Groups -- Complexity -- Cryptology}, 4(2):241--299, 2012.
\newblock \href{https://doi.org/10.1515/gcc-2012-0016}{\textsc{doi}
  \texttt{10.1515/gcc-2012-0016}}.

\bibitem{MarkeySchnoebelen2004}
Nicolas Markey and Philippe Schnoebelen.
\newblock A {PTIME}-complete matching problem for {SLP}-compressed words.
\newblock {\em Information Processing Letters}, 90(1):3--6, 2004.
\newblock \href{https://doi.org/10.1016/j.ipl.2004.01.002}{\textsc{doi}
  \texttt{10.1016/j.ipl.2004.01.002}}.

\bibitem{MehlhornSundarUhrig1997}
Kurt Mehlhorn, R.~Sundar, and Christian Uhrig.
\newblock Maintaining dynamic sequences under equality tests in polylogarithmic
  time.
\newblock {\em Algorithmica}, 17(2):183--198, 1997.
\newblock \href{https://doi.org/10.1007/BF02522825}{\textsc{doi}
  \texttt{10.1007/BF02522825}}.

\bibitem{MiyazakiShinoharaTakeda1997}
Masamichi Miyazaki, Ayumi Shinohara, and Masayuki Takeda.
\newblock An improved pattern matching algorithm for strings in terms of
  straight-line programs.
\newblock In {\em Combinatorial Pattern Matching, {CPM} 1997}, volume 1264 of
  {\em Lecture Notes in Computer Science}, pages 1--11. Springer, 1997.
\newblock \href{https://doi.org/10.1007/3-540-63220-4\_45}{\textsc{doi}
  \texttt{10.1007/3-540-63220-4\_45}}.

\bibitem{Plandowski1994}
Wojciech Plandowski.
\newblock Testing equivalence of morphisms on context-free languages.
\newblock In {\em Algorithms -- ESA '94}, volume 855 of {\em Lecture Notes in
  Computer Science}, pages 460--470. Springer, 1994.
\newblock \href{https://doi.org/10.1007/BFb0049431}{\textsc{doi}
  \texttt{10.1007/BFb0049431}}.

\bibitem{Rytter2003}
Wojciech Rytter.
\newblock Application of {Lempel}--{Ziv} factorization to the approximation of
  grammar-based compression.
\newblock {\em Theoretical Computer Science}, 302(1--3):211--222, 2003.
\newblock \href{https://doi.org/10.1016/S0304-3975(02)00777-6}{\textsc{doi}
  \texttt{10.1016/S0304-3975(02)00777-6}}.

\bibitem{Vijayaraghavan2026}
T.~C. Vijayaraghavan.
\newblock The complexity of logarithmic space bounded counting classes.
\newblock \href{https://arxiv.org/abs/2507.23563v4}{arXiv:2507.23563v4
  [cs.CC]}, 2026.
\newblock \href{https://doi.org/10.48550/arXiv.2507.23563}{\textsc{doi}
  \texttt{10.48550/arXiv.2507.23563}}.

\bibitem{Vollmer1999}
Heribert Vollmer.
\newblock {\em Introduction to Circuit Complexity: A Uniform Approach}.
\newblock Texts in Theoretical Computer Science. An {EATCS} Series. Springer,
  Berlin, Heidelberg, 1999.
\newblock \href{https://doi.org/10.1007/978-3-662-03927-4}{\textsc{doi}
  \texttt{10.1007/978-3-662-03927-4}}.

\end{thebibliography}

\appendix

\clearpage

\section{Appendix}

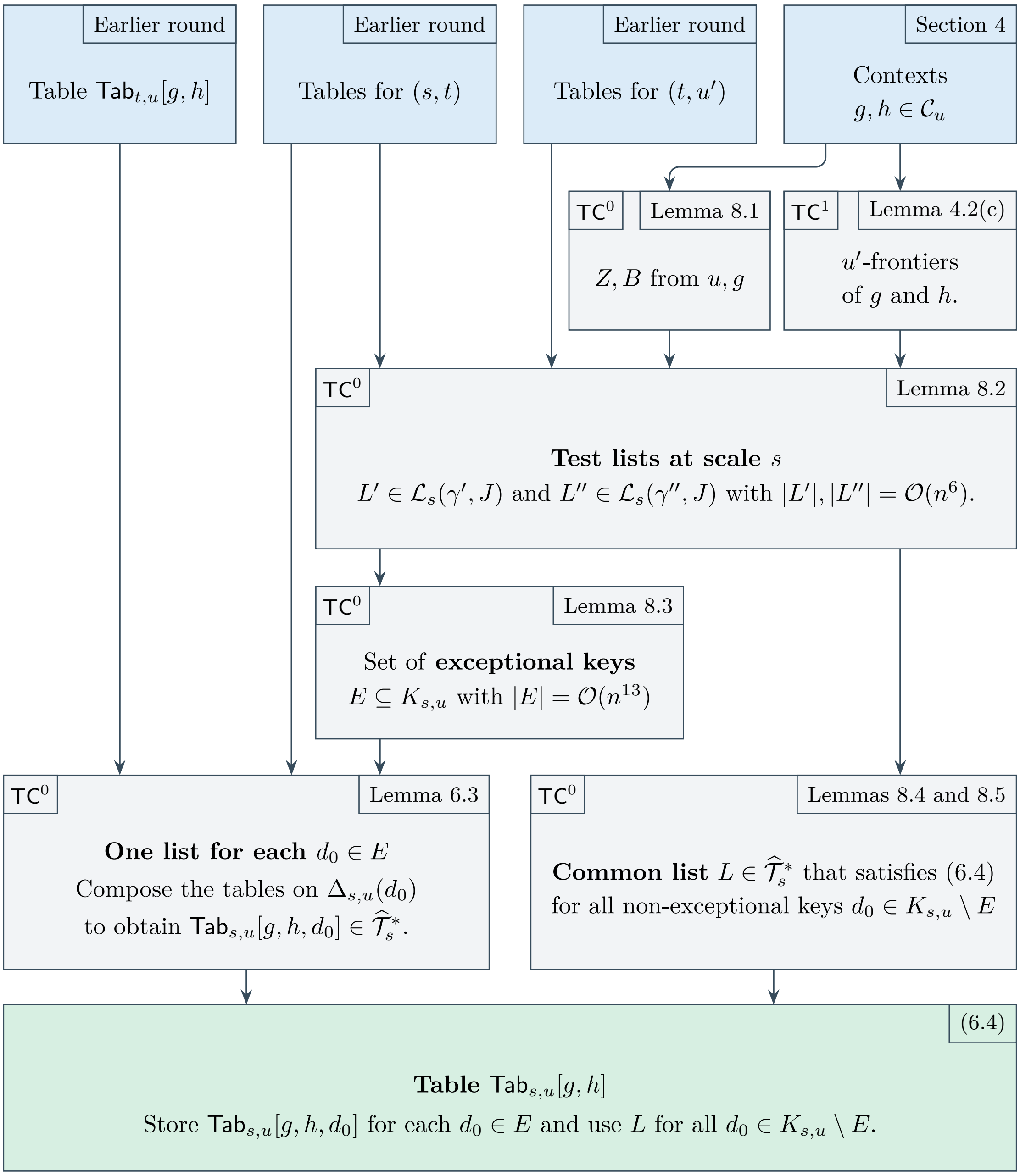
\begin{figure}[!htp]
\centering
\begin{tikzpicture}[x=1mm,y=.84mm,font=\small,
    box/.style={draw=outline,line width=.5pt,inner sep=2mm,outer sep=0pt,
      align=center,fill=stepfill,minimum height=20mm},
    input/.style={box,fill=inputfill,minimum width=33.5mm},
    branch/.style={box,minimum width=70mm,minimum height=28mm},
    source/.style={anchor=north east,draw=outline,line width=.5pt,
      font=\footnotesize,inner xsep=1.5mm,inner ysep=.8mm,outer sep=0pt,minimum height=5.5mm},
    complexity/.style={source,anchor=north west,inner xsep=1mm},
    arrow/.style={draw=outline,-{Stealth[length=2.2mm]},line width=.65pt,rounded corners=1.4mm}]
  \definecolor{outline}{RGB}{55,76,92}
  \definecolor{inputfill}{RGB}{219,235,248}
  \definecolor{stepfill}{RGB}{242,244,246}
  \definecolor{outputfill}{RGB}{215,239,226}
  \newcommand{\boxstrut}{\rule{0pt}{8mm}}

  \node[input] (single) at (-56.25,0)
    {\boxstrut Table $\Tabs_{t,u}[g,h]$};
  \node[source] at (single.north east) {Earlier round};
  \node[input] (tables-st) at (-18.75,0)
    {\boxstrut Tables for $(s,t)$};
  \node[source] at (tables-st.north east) {Earlier round};
  \node[input] (tables-tuprime) at (18.75,0)
    {\boxstrut Tables for $(t,u')$};
  \node[source] at (tables-tuprime.north east) {Earlier round};
  \node[input] (contexts) at (56.25,0)
    {\boxstrut Contexts\\[.6mm]$g,h\in\CG_u$};
  \node[source] at (contexts.north east) {Section~\ref{sec-front}};

  \node[box,minimum width=29mm] (distance) at (23,-32)
    {\boxstrut $Z,B$ from $u,g$};
  \node[complexity] at (distance.north west) {$\TC^0$};
  \node[source] at (distance.north east) {Lemma~\ref{lem-distance}};
  \node[box,minimum width=33.5mm] (frontiers) at (contexts |- distance)
    {\boxstrut $u'$-frontiers\\[.6mm]of $g$ and $h$.};
  \node[complexity] at (frontiers.north west) {$\TC^1$};
  \node[source] at (frontiers.north east) {Lemma~\ref{lem-front}(c)};
  \draw[arrow] ([xshift=6mm]contexts.south west) -- ++(0,-4) -| (distance.north);
  \draw[arrow] (contexts.south) -- (frontiers.north);

  \node[box,minimum width=101mm,minimum height=26mm] (lists) at (22.5,-66) {
    \boxstrut\textbf{Test lists at scale $s$}\\[.8mm]
    $\tests' \in\Rep_s(\gamma',J)$ and
    $\tests''\in\Rep_s(\gamma'',J)$
    with $|\tests'|,|\tests''|=\bigO(n^6)$.};
  \node[complexity] at (lists.north west) {$\TC^0$};
  \node[source] at (lists.north east) {Lemma~\ref{lem-self}};
  \coordinate (tuprime-output) at ([xshift=4mm]tables-tuprime.south west);
  \foreach \origin in {tables-st.south,tuprime-output,distance.south,frontiers.south}
    \draw[arrow] (\origin) -- (\origin |- lists.north);

  \node[box,minimum width=53mm,minimum height=22mm] (keys) at (-1.5,-101) {
    \boxstrut Set of \textbf{exceptional keys}\\[.8mm]
    $E\subseteq K_{s,u}$ with $|E|=\bigO(n^{13})$};
  \node[complexity] at (keys.north west) {$\TC^0$};
  \node[source] at (keys.north east) {Lemma~\ref{lem-exceptional}};
  \draw[arrow] (tables-st.south |- lists.south) -- (tables-st.south |- keys.north);

  \node[branch] (individual) at (-38,-137) {
    \boxstrut\textbf{One list for each $d_0\in E$}\\[1.2mm]
    Compose the tables on $\Delta_{s,u}(d_0)$ \\[.6mm]
    to obtain $\Tabs_{s,u}[g,h,d_0]\in\pEt_s^*$.};
  \node[complexity] at (individual.north west) {$\TC^0$};
  \node[source] at (individual.north east) {Lemma~\ref{lem-compose}};
  \node[branch] (common) at (38,-137) {
    \boxstrut\textbf{Common list} $\tests\in\pEt_s^*$ that satisfies~\eqref{eq-table}\\[.6mm]
    for all non-exceptional keys
    $d_0\in K_{s,u}\setminus E$};
  \node[complexity] at (common.north west) {$\TC^0$};
  \node[source] at (common.north east) {Lemmas~\ref{lem-common-size} and~\ref{lem-common}};

  \coordinate (st-output) at ([xshift=4mm]tables-st.south west);
  \foreach \origin in {single.south,st-output}
    \draw[arrow] (\origin) -- (\origin |- individual.north);
  \draw[arrow] (tables-st.south |- keys.south) -- (tables-st.south |- individual.north);
  \draw[arrow] (frontiers.south |- lists.south) -- (frontiers.south |- common.north);

  \node[box,fill=outputfill,minimum width=146mm,minimum height=24mm] (table) at (0,-174) {
    \boxstrut\textbf{Table $\Tabs_{s,u}[g,h]$}\\[1.5mm]
    Store $\Tabs_{s,u}[g,h,d_0]$ for each $d_0\in E$ and use $\tests$ for all $d_0\in K_{s,u}\setminus E$.};
  \node[source] at (table.north east) {\eqref{eq-table}};
  \foreach \origin in {individual,common}
    \draw[arrow] (\origin.south) -- (\origin.south |- table.north);
\end{tikzpicture}
\caption{Construction of $\Tabs_{s,u}[g,h]$ in Section~\ref{sec-many}
for $g,h\in\CG_u$ and scales $s < u$ with $u/s>m^2$.
Here $s<t<u'=u/m<u$. 
}
\label{fig-table}
\end{figure}
\end{document}